# Model Edge or Model Miscalibration? A Prospective Test on Polymarket Tennis

Dmitrii Yushkov

New Economic School and HSE University, Moscow, Russia

dyushkov@nes.ru · ORCID 0009-0001-6632-3705

The Electronic Companion follows the references. The use of generative AI is disclosed in Section 3.2. The author declares no competing interests; this research received no specific grant.

# Model Edge or Model Miscalibration? A Prospective Test on Polymarket Tennis

## Abstract

Studies that report a machine-learning model beating a betting market usually rest the claim on the model’s disagreement with the price. A miscalibrated model also disagrees with a correct price, so the disagreement alone cannot show that the price is wrong. This paper separates the two explanations on tennis markets of the prediction exchange Polymarket, using probabilities that live models wrote to a log before each match was played (April–June 2026, 5,498 resolved markets, mostly lower-tier events). Calibration of the pre-match price is not rejected, while the live models are overconfident; a rebuilt model is calibrated but still ranks matches worse than the price. With the current price controlled, the models predict part of the price’s movement a day before play, mostly where trading has not yet begun. Once it has, no added information about the outcome is detected, and no strategy of buying at the quoted price earns a return significantly above zero, although the test cannot exclude an edge of about five per cent. For traders, model builders and platforms, the paper gives inexpensive checks that separate a real edge from a calibration error before capital is committed.

# 1. Introduction

Betting markets have long served as a test of market efficiency (Abinzano et al., 2019; Forrest et al., 2005), and a growing applied literature reports that machine-learning models can beat them. The claim almost always rests on the model’s edge, the gap between its probability and the market’s current price. Two questions about it are rarely asked. The first is whether the price already contains what the model knows. The second is whether the gap reflects an error in the price at all: a miscalibrated model disagrees with a correct price mechanically, and telling the two apart requires conditioning on the current price. In the language of forecast evaluation, the question is whether the price encompasses the model (Fair & Shiller, 1990). For anyone committing capital on a model’s disagreement with a market, the answer decides whether the disagreement is an opportunity or a defect of the model.

The test case is tennis on Polymarket, a young prediction exchange with an order book and a taker fee. I ran the test prospectively: live gradient-boosted ensembles wrote their probabilities to a log before each match was played, so the record cannot contain look-ahead. The calibration results rest on that log or on a holdout fixed in advance; the remaining analyses are exploratory, and §3.4 says which is which.

Calibration of the market’s pre-match price is not rejected on 5,498 resolved markets, while the live models are overconfident. A rebuilt model, built as a control, is calibrated, yet on the 486 matches it shares with the market it ranks matches worse than the price, and no recalibration changes a ranking. Three diagnostics then separate edge from miscalibration. With the current price controlled, the model predicts part of the pre-start price a day out, mostly where there is no real price yet. An encompassing test on the outcome, invariant to any Platt recalibration of the model, detects no contribution once the order book has formed. Without the price control the edge coefficient turns negative, which is omitted-variable bias rather than a pricing error. No cell of a trading grid built on the live models earns a gross return significantly above zero, although the grid cannot tell an edge of about 5% from none.

That a market outranks tennis models is not new (Kovalchik, 2016). The contribution is the design, a prediction market, purpose-built models, one matched sample and forecasts logged before the outcomes were known, together with checks that any study of a model against a market can run on data it already holds. The scope is narrow: one venue, one sport, late April to mid-June 2026, mostly Challenger and ITF events, and the rebuild is a control rather than a serious attempt at a winning model. The claim is therefore not that no model can beat this market, but that in this sample the edge such a study would report is accounted for by a signal the price absorbs and a specification artifact. Sections 2 to 6 cover related work, data and methods, results, a discussion with managerial implications, and conclusions.

## 2. Related Work

Prediction markets aggregate dispersed information (Wolfers & Zitzewitz, 2004) and forecast well in the long run (Berg et al., 2008). Polymarket’s prices track realized frequencies and slightly outperform bookmaker odds (Reichenbach & Walther, 2025), with calibration that depends on the domain (Le, 2026), and on Kalshi the calibration of sports contracts varies with time to expiry (Moshrefi, 2026). For tennis, Kovalchik (2016) finds a bookmaker consensus ahead of eleven statistical and rating-based models, and the favourite–longshot bias is stronger in matches between lower-ranked players (Lahvička, 2014).

A parallel literature reports models beating betting prices (Hubáček et al., 2019; Kaunitz et al., 2017). Hubáček and Šír (2023) show that an inferior model can profit from a bookmaker’s biases and the taker’s structural advantage, premises an order book with a taker fee removes, and returns are a weak basis for such claims (Wunderlich & Memmert, 2020). A tennis strategy built on Wikipedia page views reported sustained returns (Ramirez et al., 2023) until a replication traced much of the profit to one bet at erroneous odds (Clegg & Cartlidge, 2024), and a graph-neural-network study that first reported returns against Pinnacle (Clegg & Cartlidge, 2025) found in its revision that Pinnacle’s odds encompass the model (Clegg & Cartlidge, 2026). Model miscalibration is rarely considered as an alternative explanation of an edge; Walsh and Joshi (2024), who argue for selecting betting models on calibration rather than accuracy, come closest.

Whether one forecast contains the information in another is the question of forecast encompassing (Chong & Hendry, 1986; Fair & Shiller, 1990). Kamstra and Kennedy (1998) combine probability forecasts of binary events through a logit regression, and Clements and Harvey (2011) show that the verdict can depend on the form of the combination. The price regressions of §4.3 are Fair–Shiller regressions, and the outcome test of §4.4 is a logit combination of this form. A fuller review is in Section S8 of the Electronic Companion (EC).

# 3. Data and Methods

## 3.1 The market and the data

Polymarket lists markets on professional tennis matches. Each market has two tokens, one per player, and a token pays one dollar if its player wins. Trading runs on an order book settled on-chain, not against a bookmaker’s quotes (Dubach, 2026; Tsang & Yang, 2026). Against a bookmaker an informed bettor can pick off a stale line, while on an order book with a taker fee the same trade pays to cross the spread.

For each market my collector subscribed to one token. The choice was fixed when the market was deployed and does not depend on the price or on any model output. I call this token the tracked side and read the market’s probability as the midpoint of its best bid and ask, the mid. Executable prices enter only in §4.5.

Sports markets charge the taker a fee proportional to $p(1 - p)$ on the notional; makers pay nothing and receive a rebate (Polymarket, 2026). The rate was 0.03 from March 2026 and 0.05 from July 2026. The fee applies to markets deployed from 30 March 2026 (Rybaltowski, 2026), tennis markets are deployed one to three days before play, and my sample starts four weeks later, so I treat every market in it as fee-bearing at 0.03. The public catalog has no fee field, so this rests on the deployment rule.

The collector ran from 27 April to 13 June 2026. Table 1 lists the populations used in the paper. The order-book history covers 6,458 markets in 1.7 million snapshot rows, and every price in the paper is read from it. The resolved catalog supplies outcomes for 5,874 markets. The calibration sample of §4.1 is the 5,498 resolved markets with a valid mid, or 5,485 without walkovers and retirements. No Pinnacle closing line is available for this window; closing lines from other bookmakers and from the Betfair Exchange exist for a small, mostly main-tour slice of the sample, which §4.6 uses.

**Table 1.** *Populations Used in the Paper*

| Population | $n$ | Side |
| --- | --- | --- |
| Order-book history | 6,458 | market |
| Resolved catalog | 5,874 | market |
| Calibration sample | 5,498 | market |
| Calibration sample without walkovers and retirements | 5,485 | market |
| Per-scan prediction log, V2 | 2,039 | model |
| Per-scan prediction log, V3 | 2,042 | model |
| Matched sample, V2 | 1,921 | model and market |
| Matched sample, V3 | 1,925 | model and market |

*Note.* The rows follow different membership rules and are not nested. The entry logs of the live models, a separate population, are described in EC S4.

## 3.2 Models and the prospective protocol

Three versions of a gradient-boosted ensemble (XGBoost) ran live during the window. Before each match they wrote a probability for the tracked side to a timestamped shadow log. I report the two later versions, V2 and V3, which differ from V1 in features and ensembling. Every probability was logged before its match resolved, so the live results cannot contain look-ahead by the design of the record.

The model probability used throughout is the one from a market’s first logged scan. It was written a median of 20.2 hours before scheduled start (interquartile range 15.6–34.6 hours) and never updated. The per-scan log holds predictions for 2,039 markets (V2) and 2,042 (V3). Those that resolved and have a pre-start price form the matched samples, 1,921 markets for V2 and 1,925 for V3, with 1,918 in common (EC S4). The models chose which markets to price, roughly a third of the resolved population, so every comparison with the market is made on the matched sample.

To answer the objection that the live models were simply badly built, I built a fourth model, V4, as a control rather than a trading system: a CatBoost model trained on an independently assembled match ledger, with match state replayed causally and strictly ordered time splits. Training data run up to December 2023, validation covers 2024, and of two held-out periods one ends 22 April 2026 and one starts 27 April 2026, inside the Polymarket window; any calibrator is fit on the validation year only. Its probabilities were computed offline, so the look-ahead guarantee of the shadow log does not cover it. Joined to markets by player pair and date, it covers 486 matches, 345 of them under a strict exact-date, full-name rule (EC S1).

The protocol also kept out a leak I later found in my own data: the resolved catalog rewrites each market’s row on every scan, so a rating read from it after the match is the post-match value. The live models read their features when they predicted, so the leak could not reach the prospective record (§5.2).

**Use of generative AI.** Claude (Anthropic; Claude Opus 4.6, 4.7, 4.8, 5 and 5.5 and Claude Fable 5), a large language model, was used between April and November 2026 to write and run the analysis code behind every table and figure, to propose and critique analyses, to support the literature search and the checking of references, and to draft and edit the English text of every section. The research question, the design of the logging protocol and the data collection, the choice of most specifications and tests, the decisions on which results to report or withdraw, and the conclusions are the author’s. Every number reported here was traced by script to a recorded source artefact; the author reviewed the text and takes full responsibility for it.

### 3.3 Horizons, book states and the edge

I read the mid at five horizons before scheduled start: T-24h, T-12h, T-6h, T-2h and T-30m. The pre-start price is the last mid observed at least fifteen minutes before scheduled start. Start times in tennis are nominal, so the last minutes mix pre-match and in-play quotes, and the pre-start price is not a closing line in the betting sense. For calibration the anchor is T0, the last mid at or before scheduled start.

Many markets are listed well before anyone trades them, and until then the book often shows a placeholder quote spanning most of the price scale, for example 0.03 against 0.97, whose mid sits near one half and says nothing about the outcome. I call a book tight when the spread on the tracked side is below 0.05 and wide otherwise. The model’s edge at horizon $h$ is its signed disagreement with the mid, $e^{(h)} = \hat{p} - p^{(h)}$, where $\hat{p}$ is the model probability and $p^{(h)}$ the mid.

### 3.4 Specifications and inference

To ask whether the model anticipates where the price settles, I regress the pre-start price $p^{\text{pre}}$ at each horizon on four sets of regressors:

$$p^{\text{pre}} = \alpha + \beta_{\text{mkt}} p^{(h)} + \varepsilon, \tag{A}$$

$$p^{\text{pre}} = \alpha + \beta_{\text{mkt}} p^{(h)} + \beta_{\text{model}} \hat{p} + \varepsilon, \tag{B}$$

$$p^{\text{pre}} = \alpha + \beta_{\text{edge}} e^{(h)} + \varepsilon, \tag{C}$$

$$p^{\text{pre}} = \alpha + \beta_{\text{mid}} p^{(h)} + \beta_{\text{edge}} e^{(h)} + \varepsilon. \tag{D}$$

A is the market-only baseline and B adds the model. D, the edge with the current price controlled, is the same fit as B: since $e = \hat{p} - p^{(h)}$, the two pairs of regressors span the same plane, so

$$\beta_{\text{edge}}^{\text{D}} = \beta_{\text{model}}^{\text{B}}, \qquad \beta_{\text{mid}}^{\text{D}} = \beta_{\text{mkt}}^{\text{B}} + \beta_{\text{model}}^{\text{B}}. \tag{1}$$

C drops the current price. It is not a weaker version of D but a different estimand, and §4.3 shows that it carries an omitted-variable term that has nothing to do with the model.

The market-only $R^2$ rises from about 0.77 at T-24h to 0.99 at T-30m, which mechanically compresses any gain from adding the model near the start. I therefore report the partial $r^2 = (R^2_{\text{B}} - R^2_{\text{A}})/(1 - R^2_{\text{A}})$, the share of the variance left after the market that the model explains. The regressions are unweighted OLS, with standard errors clustered by tournament where a coefficient carries weight; of the fourteen coefficients significant under conventional standard errors, thirteen stay significant under clustering by tournament, by player and two-way (Cameron et al., 2011; EC S0).

Calibration is measured in two ways. ECE10 is the gap between the mean forecast and the observed frequency in ten equal-width bins, weighted by bin count. Because it is biased upward in small samples, I report each value against a null floor, the ECE10 a perfectly calibrated forecaster would show at that sample size, simulated by drawing outcomes from the forecast’s own probabilities. The Spiegelhalter (1986) statistic tests calibration directly,

$$Z = \Sigma_i (y_i - p_i)(1 - 2p_i) \,/\, [\Sigma_i \, p_i(1 - p_i)(1 - 2p_i)^2]^{1/2} \rightarrow \mathrm{N}(0, 1) \text{ under } H_0, \tag{2}$$

where $y_i$ is the outcome and $Z > 0$ indicates overconfidence. Both measures are applied to the market and to every model in the same way.

The calibration results of §4.1–§4.2 are confirmatory: they rest on the shadow log or on a holdout fixed in advance. The robustness checks around them and the analyses of §4.3–§4.5 are exploratory: they involve many cells and secondary specifications, carry no multiplicity correction, and the outcome tests of §4.4 and the recalibrated grid of §4.5 were added after the main analysis. For two follow-up checks I wrote down how each outcome would be reported before computing it (EC S5). For a negative finding the lack of correction is the conservative direction.

# 4. Results

## 4.1 Calibration of the market price

At T0 calibration of the tracked-side mid is not rejected (Figure 1, Table 2). ECE10 is 0.0088 over $N = 5{,}498$ markets, and the Spiegelhalter test gives $Z = -0.27$ ($p = 0.79$). Against its null floor the market sits at 0.63, at the 6.8th percentile of the simulated distribution; the null treats matches as independent and may be too wide, so I do not lean on the ratio. The result holds under other binnings, anchors and samples (EC S5). No favourite–longshot bias is detected: the two extreme bins deviate in its direction, by −0.0037 and +0.0245, but the interval on each observed frequency covers the mean forecast.

**Table 2.** *Bin-Level Calibration of the Tracked-Side Mid at the Anchor*

| Bin | $n$ | Mean $p$ | Observed | Observed − predicted | 95% CI on observed |
| --- | --- | --- | --- | --- | --- |
| 0–10% | 213 | 0.0647 | 0.0610 | −0.0037 | [0.036, 0.102] |
| 10–20% | 370 | 0.1521 | 0.1514 | −0.0008 | [0.118, 0.191] |
| 20–30% | 515 | 0.2494 | 0.2524 | +0.0030 | [0.217, 0.292] |
| 30–40% | 668 | 0.3537 | 0.3653 | +0.0116 | [0.330, 0.403] |
| 40–50% | 782 | 0.4549 | 0.4693 | +0.0144 | [0.435, 0.504] |
| 50–60% | 1,025 | 0.5389 | 0.5249 | −0.0140 | [0.494, 0.555] |
| 60–70% | 698 | 0.6519 | 0.6547 | +0.0029 | [0.619, 0.689] |
| 70–80% | 548 | 0.7488 | 0.7536 | +0.0048 | [0.716, 0.788] |
| 80–90% | 420 | 0.8473 | 0.8500 | +0.0027 | [0.813, 0.881] |
| 90–100% | 259 | 0.9330 | 0.9575 | +0.0245 | [0.926, 0.976] |

*Note.* Hours to start ≥ 0, ten equal-width bins, $N$ = 5,498. Weighted ECE10 = 0.0088. Wilson intervals on the observed frequency, not on the difference.

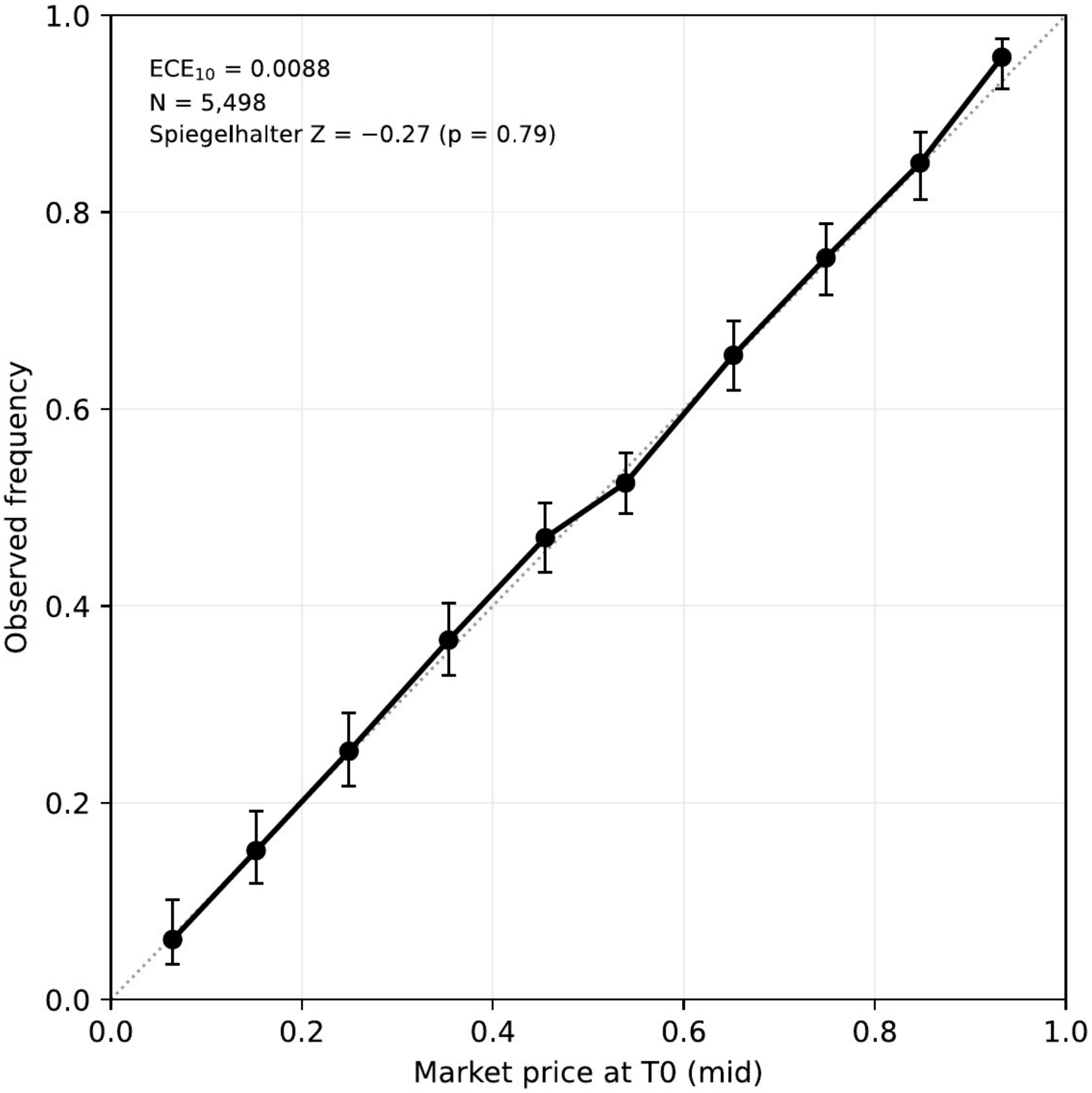

**Figure 1.** *Market Calibration at the Anchor*

*Note.* Reliability curve for the tracked-side mid at hours to start ≥ 0, ten equal-width bins, $N = 5,498$, against the diagonal; bin counts are in Table 2. The annotation carries ECE10 = 0.0088 and $Z = −0.27$ ($p = 0.79$), both read on this sample.

Alt text: Reliability curve of the market probability against observed win frequency in ten bins; the points lie close to the diagonal across the whole range.

The market also beats the usual baselines. A constant 0.5 has log-loss 0.693 against the market’s 0.574. A logistic model on the tournament Elo rating, read the way the live system read it at first scan, reaches an AUC of 0.675 on the 1,540 matches where the rating was recorded, against the market’s 0.734 at T0, a paired difference of +0.059 (95% CI [+0.040, +0.078]). Read from the resolved catalog instead, the same baseline reaches 0.784 and appears to beat the market; that is the leak of §3.2.

A day out the Spiegelhalter test rejects ($Z = +3.00$ on 1,611 markets, $p = 0.0027$), and from T-12h on it no longer does. The day-out statistic is carried largely by 66 markets in one price bin, and 37 of them fall in a gap of the independent outcome feed I could check them against, so I report it as a diagnostic rather than a deviation (EC S5).

## 4.2 Calibration and ranking of the models

On their matched samples the live ensembles are miscalibrated and calibration of the market is not rejected. First-scan ECE10 is 0.1315 for V2 and 0.1219 for V3, against the market’s 0.0230 and 0.0227 on the same markets. The models sit at 5.1–5.6 times their noise floors, the market on its floor (ratio 0.78), and the Spiegelhalter test rejects both models ($Z = 16.7$ and 15.2). The error is an extremization concentrated in the tails: for V2 the largest bin deviations are +0.198 in the lowest decile ($n = 89$) and −0.203 in the 70–80% bin ($n = 245$), and V3 looks the same (Figure 2).

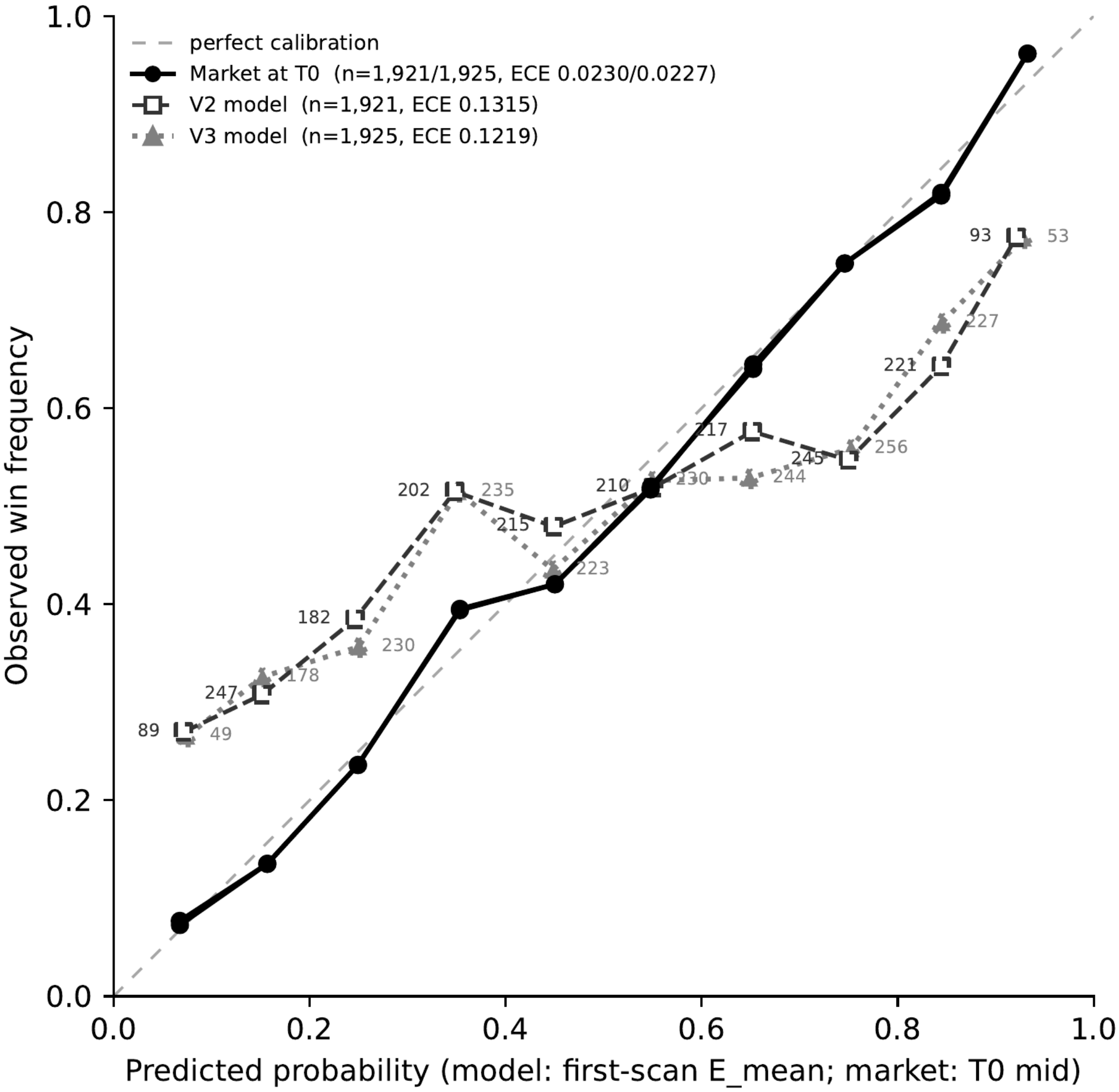

**Figure 2.** *Live Ensembles Against the Market on the Matched Samples*

*Note.* First-scan ensemble probabilities for V2 ($n = 1,921$) and V3 ($n = 1,925$), overlaid on the market mid for the same markets, ten equal-width bins with counts. The models’ error is concentrated in the tails.

Alt text: Reliability curves of two model versions and of the market on the same matches; the model curves are flatter than the diagonal, above it at low probabilities and below it at high ones, while the market curve stays near the diagonal.

The distortion is one of scale, not of order. Platt (1999) scaling fitted in-sample, an upper bound on what it could achieve out of sample, brings both models to market-level calibration (ECE10 0.0258 for V2 and 0.0182 for V3), with slopes of 0.393 and 0.391 that mark an overconfident forecast. A monotone map cannot change the ranking, though, and the ranking is where the gap is: first-scan AUC is 0.638 for V2 and 0.627 for V3, against the market’s 0.738 and 0.739. V3 even ranks worse than its own rating input (EC S8). The gap is not a matter of when each side is read: within bands of book quality at the moment the model writes, the model trails the market in all six bands with a real book, significantly in four (EC Table S12).

The rebuild is calibrated. V4 reaches an ECE10 of 0.0277 on its held-out period inside the Polymarket window, at 0.84 of its null floor, and the Spiegelhalter test does not reject it ($Z = 1.87$, $p = 0.062$), although the statistic is positive, a residual overconfidence. This is consistent with the live models’ error lying in their pipeline rather than in the model class, but the rebuild differs from them in learner, ledger, splits and features at once, and I ran no ablation, so it cannot show which change did the work (EC S8).

On the market’s own matches the rebuild is calibrated and still ranks worse (Table 3). On the 486 joined matches the Spiegelhalter test rejects neither V4 nor the market ($Z = +0.86$ and $-0.12$), and the calibration comparison does not separate them (paired ECE10 difference $+0.019$, $[-0.024, +0.048]$). V4’s AUC is 0.670 against the market’s 0.735, a paired difference of $-0.065$ ($[-0.104, -0.027]$), $-0.082$ on the strict join and $-0.057$ ($[-0.093, -0.020]$) with the market read six hours out; Brier scores order the same way. The gap comes mostly from markets first quoted less than a day before the match: on the 183 already quoted a day before it is $-0.029$, with an interval covering zero. Calibration is necessary but not sufficient (Walsh & Joshi, 2024). The joined sample comes mostly from WTA 125 and Challenger events, so the result holds there and not automatically on the main tour.

**Table 3.** *The Rebuilt Model Against the Market on Their Common Matches*

| Join | Market read at | $n$ | ECE10 V4 (ratio) | ECE10 market (ratio) | AUC V4 | AUC market | ΔAUC [95% CI] |
| --- | --- | --- | --- | --- | --- | --- | --- |
| Loose | T0 | 486 | 0.0398 (0.88) | 0.0590 (1.27) | 0.670 | 0.735 | −0.065 [−0.104, −0.027] |
| | T-24h | 183 | 0.0543 (0.76) | 0.0520 (0.69) | 0.664 | 0.623 | +0.042 [−0.028, +0.112] |
| | T-6h | 483 | 0.0375 (0.81) | 0.0458 (0.97) | 0.669 | 0.725 | −0.057 [−0.093, −0.020] |
| Strict | T0 | 345 | 0.0510 (0.96) | 0.0829 (1.47) | 0.658 | 0.739 | −0.082 [−0.131, −0.032] |
| | T-24h | 129 | 0.0674 (0.81) | 0.0719 (0.83) | 0.655 | 0.626 | +0.030 [−0.067, +0.127] |
| | T-6h | 342 | 0.0534 (1.01) | 0.0572 (1.04) | 0.656 | 0.729 | −0.073 [−0.121, −0.025] |

*Note.* Loose is the full join, strict the exact-date, full-name subset. Ratio is ECE10 over the null floor at that sample size; the paired AUC difference carries a bootstrap interval. Both series lie inside their own null bands at these sample sizes and the calibration comparison does not separate them: at the anchor on the loose join the paired ECE10 difference is +0.019 in V4’s favour with a bootstrap interval of [−0.024, +0.048]. The ordering reverses on AUC, and Brier scores order with AUC (0.229 against 0.209 at the anchor on the loose join). The T-24h rows compare V4 with markets of which only 103 of 183 are quoted with a spread below 0.05 and are not read as a comparison with a formed market.

### 4.3 The model and the future price

With the model’s disagreement controlled (specification D), the coefficient on the current mid stays between 0.997 and 1.032 for both models at every horizon from T-24h to T-30m (Table 4). This is a slope indistinguishable from one, not a test of unbiasedness.

**Table 4.** *Horizon Regressions of the Pre-Start Price*

| Model | Horizon | $n$ | $\beta_{\text{mkt}}$ | $\beta_{\text{model}}$ | SE | $\beta_{\text{mid}}$ | Partial $r^2$ | $R^2$ (market) |
| --- | --- | --- | --- | --- | --- | --- | --- | --- |
| V2 | T-24h | 1,047 | 0.8847 | +0.1244 | 0.0147 | 1.0092 | 6.44% | 0.7673 |
| | T-12h | 1,837 | 0.9694 | +0.0405 | 0.0065 | 1.0099 | 2.10% | 0.9229 |
| | T-6h | 1,949 | 0.9814 | +0.0180 | 0.0045 | 0.9994 | 0.81% | 0.9612 |
| | T-2h | 1,978 | 0.9896 | +0.0082 | 0.0036 | 0.9978 | 0.26% | 0.9749 |
| | T-30m | 1,991 | 0.9936 | +0.0070 | 0.0025 | 1.0005 | 0.40% | 0.9882 |
| V3 | T-24h | 1,045 | 0.8719 | +0.1597 | 0.0149 | 1.0317 | 9.90% | 0.7689 |
| | T-12h | 1,840 | 0.9826 | +0.0268 | 0.0070 | 1.0094 | 0.79% | 0.9192 |
| | T-6h | 1,952 | 0.9886 | +0.0092 | 0.0047 | 0.9979 | 0.19% | 0.9612 |
| | T-2h | 1,981 | 0.9940 | +0.0028 | 0.0038 | 0.9969 | 0.03% | 0.9752 |
| | T-30m | 1,994 | 0.9955 | +0.0050 | 0.0026 | 1.0005 | 0.19% | 0.9883 |

*Note.* Specification-B coefficients on the current mid ($\beta_{\text{mkt}}$) and on the model probability ($\beta_{\text{model}}$); the specification-D coefficient on the mid is their sum ($\beta_{\text{mid}}$, §3.4). Standard errors are conventional; partial $r^2$ is $t^2/(t^2 + \text{df})$. The rebuild’s coefficients are reported in EC S2, because V4 is fitted on its own 183 markets and the two are not a like-for-like comparison.

The coefficient that matters for a bet, the edge with the current price controlled, equals $\beta_{\text{model}}^{\text{B}}$. It is positive at every horizon and decays toward the start, from +0.124 at T-24h to +0.007 at T-30m for V2 and from +0.160 to +0.005 for V3 (Table 4). The model’s share of the variance left after the market is 6.4% (V2) and 9.9% (V3) at T-24h, 2.1% and 0.8% at T-12h, and under one percent from T-6h on.

The day-out share comes from books that have not formed. The share of markets quoted with a spread below 0.05 rises from 58% at T-24h to 91% at T-12h and 97% at T-6h. Refitting at T-24h within the two strata splits the peak. Where the book is tight ($n = 610$ and 611) the model adds 0.13% for V2 ($\beta = +0.0099$, SE 0.0114, $p = 0.38$) and 1.7% for V3 ($\beta = +0.0386$, SE 0.0119, $p = 0.001$; $p = 0.025$ clustered on tournament); where it is wide ($n = 437$ and 434) it adds 14.2% and 18.1%. The split does not depend on the 0.05 cut, on forecasts written after the horizon, or on the model (EC S2), but the strata separate market states, not randomized conditions, so I read it descriptively. Nor is the wide-stratum share specific to the model: a first-scan Elo probability in its place explains twice as much of the remaining variance there and almost none in the tight stratum (EC S8). The wide stratum measures how far any outside probability sits from a mid pinned near one half.

The naive specification gives the opposite sign. Regressing the pre-start price on the edge without the current mid (specification C) yields a coefficient that is negative and grows toward the start, from −0.077 at T-24h to −0.341 at T-30m for V3. This is omitted-variable bias, and it can be computed exactly. With $e = \hat{p} - p^{(h)}$,

$$\beta_{\text{edge}}^{\text{C}} = \beta_{\text{model}}^{\text{B}} + \beta_{\text{mid}}^{\text{D}} \cdot \delta, \qquad \delta = \text{Cov}(p^{(h)}, e) / \text{Var}(e), \tag{3}$$

and $\delta$ is negative whenever $\text{Cov}(p^{(h)}, \hat{p}) < \text{Var}(p^{(h)})$, which holds at every horizon here. For V2 at T-24h, where $\delta = -0.144$, $0.124 + 1.009 \cdot (-0.144) = -0.021$, which is the observed coefficient and is itself indistinguishable from zero ($p = 0.51$). A negative edge coefficient therefore measures the omission of the current price, not a market bias against the model.

## 4.4 The model and the outcome

A bettor needs to know whether the model says anything about the outcome once the price is known, a forecast-encompassing question. At each horizon I fit two logistic regressions of the tracked side’s outcome, one on the logit of the mid alone (M0) and one adding the logit of the model’s first-scan probability (M1):

$$\text{logit } \Pr(y = 1) = a + b_{\text{mkt}} \text{ logit } p^{(h)} + b_{\text{mod}} \text{ logit } \hat{p}. \tag{4}$$

The market encompasses the model when $b_{\text{mod}} = 0$. Because encompassing can depend on how the forecasts are combined (Clements & Harvey, 2011), I combine them in the logit, where a Platt recalibration of the model divides $b_{\text{mod}}$ by the Platt slope and leaves its $t$-statistic unchanged, so the verdicts hold for any Platt-recalibrated model. The horizons are the model’s first scan and T-24h to T0. At each horizon the matched set is split by the spread of the same quote into tight and wide books, and standard errors are clustered on tournament. As an out-of-sample check I refit both models leaving one tournament out at a time and compare log-loss, with intervals from a bootstrap over tournaments (Table 5).

**Table 5.** *Outcome Encompassing*

| | Horizon | Book | $n$ | $G$ | $b_{\text{mod}}$ (SE) | $p$ | ΔLL $\times 10^3$ [95% CI] |
|---|---|---|---|---|---|---|---|
| V2 | First scan | tight | 450 | 46 | +0.102 (0.067) | 0.131 | −0.2 [−3.0, +4.2] |
| | T-24h | tight | 596 | 36 | +0.000 (0.067) | 0.995 | +1.3 [+0.4, +2.5] |
| | T-12h | tight | 1,632 | 49 | −0.102 (0.048) | 0.039 | −0.6 [−3.1, +1.4] |
| | T-6h | tight | 1,838 | 49 | −0.080 (0.046) | 0.084 | −0.2 [−2.0, +1.3] |
| | T-2h | tight | 1,857 | 49 | −0.070 (0.042) | 0.101 | −0.1 [−1.5, +1.1] |
| | T0 | tight | 1,836 | 49 | −0.073 (0.043) | 0.100 | −0.2 [−1.7, +1.2] |
| | First scan | wide | 1,471 | 51 | +0.338 (0.046) | <0.001 | −20.2 [−31.5, −9.3] |
| | T-24h | wide | 417 | 45 | +0.206 (0.085) | 0.020 | −4.2 [−15.1, +6.2] |
| | T-12h | wide | 154 | 37 | +0.522 (0.185) | 0.008 | −25.6 [−64.4, +28.9] |
| V3 | First scan | tight | 452 | 46 | −0.056 (0.094) | 0.558 | +1.5 [−0.3, +3.4] |
| | T-24h | tight | 597 | 36 | +0.006 (0.067) | 0.926 | +1.0 [+0.5, +1.7] |
| | T-12h | tight | 1,632 | 49 | −0.103 (0.050) | 0.047 | −0.5 [−2.2, +1.3] |
| | T-6h | tight | 1,840 | 49 | −0.096 (0.050) | 0.063 | −0.4 [−2.0, +1.2] |
| | T-2h | tight | 1,859 | 49 | −0.086 (0.051) | 0.099 | −0.2 [−1.7, +1.4] |
| | T0 | tight | 1,838 | 49 | −0.082 (0.049) | 0.102 | −0.2 [−1.6, +1.3] |
| | First scan | wide | 1,473 | 51 | +0.358 (0.043) | <0.001 | −19.4 [−28.5, −10.2] |
| | T-24h | wide | 415 | 45 | +0.290 (0.087) | 0.002 | −9.6 [−23.5, +4.7] |
| | T-12h | wide | 158 | 37 | +0.566 (0.200) | 0.008 | −21.1 [−54.4, +28.3] |

*Note.* M0 is the logit of the tracked side’s outcome on the logit of the mid at horizon $h$; M1 adds the logit of the model’s first-scan probability. $b_{\text{mod}}$ is the M1 coefficient on the model, with its standard error clustered on tournament (CR1); $p$ is from $t$ with $G - 1$ degrees of freedom, $G$ the number of tournaments. ΔLL is the out-of-sample log-loss of M1 minus M0 under leave-one-tournament-out refitting, $\times 10^3$, with a 95% tournament-bootstrap interval; negative values favour adding the model. Tight: spread below 0.05 at the tick of the mid. The wide stratum from T-6h ($n$ between 52 and 87, $G$ between 10 and 21), the pooled stratum, model-based and likelihood-ratio $p$ values and changes in AUC are in EC Table S1.

Where the book has formed, no contribution of the model is detected. Across the twelve tight cells, two versions at six horizons, no model coefficient is significantly positive, and the estimates lie between −0.103 and +0.102. The only two that clear the 5% level under clustering are negative, both at T-12h, and neither clears it under model-based standard errors or a likelihood-ratio test. Out of sample, in ten of the twelve tight cells the log-loss difference has an interval covering zero, and in the other two, both at T-24h, adding the model makes the forecast worse. These are non-rejections: with clustered standard errors between 0.042 and 0.094, a small positive coefficient is not ruled out.

Where the book has not formed, the model does add information, for the reason found in §4.3. At first scan the wide stratum is placeholders (median spread 0.78), the mid alone reaches an out-of-sample AUC of 0.509 on V2’s sample and 0.508 on V3’s, and adding the model lowers out-of-sample log-loss by 0.020 and 0.019, with intervals excluding zero. At T-24h and T-12h none of the four out-of-sample gains in the wide stratum has an interval excluding zero. The Elo control again shows whose gain this is: on the markets where the rating is recorded it lowers out-of-sample log-loss more than the models do, and in the tight stratum it adds nothing at any horizon (EC Table S3).

The two tests can disagree. At T-12h the model’s coefficient on the pre-start price is positive (§4.3) while its coefficient on the outcome is not. The two are fitted on different samples, so I do not difference them.

## 4.5 Trading on the disagreement

The trading grid crosses five horizons from T-30h to T-2h with terciles of the model’s edge, fifteen cells per version. A position is entered once at the ask and held to resolution. The edge is measured against the offer, not the mid:

$$e_{\mathrm{A}} = \hat{p} - \mathrm{ask}_{\mathrm{A}}, \qquad e_{\mathrm{B}} = \mathrm{bid}_{\mathrm{A}} - \hat{p}. \tag{5}$$

I buy side $A$ if $e_{\mathrm{A}} > 0$, side $B$ if $e_{\mathrm{B}} > 0$, and otherwise do not trade, so the spread itself is the threshold. Returns are aggregate, $\Sigma(\text{payoff} - \text{entry} - \text{fee})/\Sigma\,\text{entry}$, with intervals from 1,000 bootstrap replications. Because the forecast is written a median of twenty hours before start, it does not yet exist at T-30h and for part of T-24h, so the two earliest columns are an upper bound rather than a backtest.

No cell has a gross return with a lower confidence bound above zero (Figure 3). The best is +6.0% ($[-1.1, +13.1]$, $n = 557$, V3 at T-12h, low tercile). The worst is significantly negative before any fee, −10.0% ([−19.7, −0.5], V3 at T-12h, high tercile). At the 0.03 fee these markets bore, five cells are significantly negative; at 0.05, eight are. The result is non-detection, not absence: the interval half-width is about 7 points at 557 trades and 13 at the sparsest cell, so the grid cannot tell a true 5% edge from zero. Every figure assumes a fill at the top of book and leaves out settlement costs and slippage, which work against a strategy.

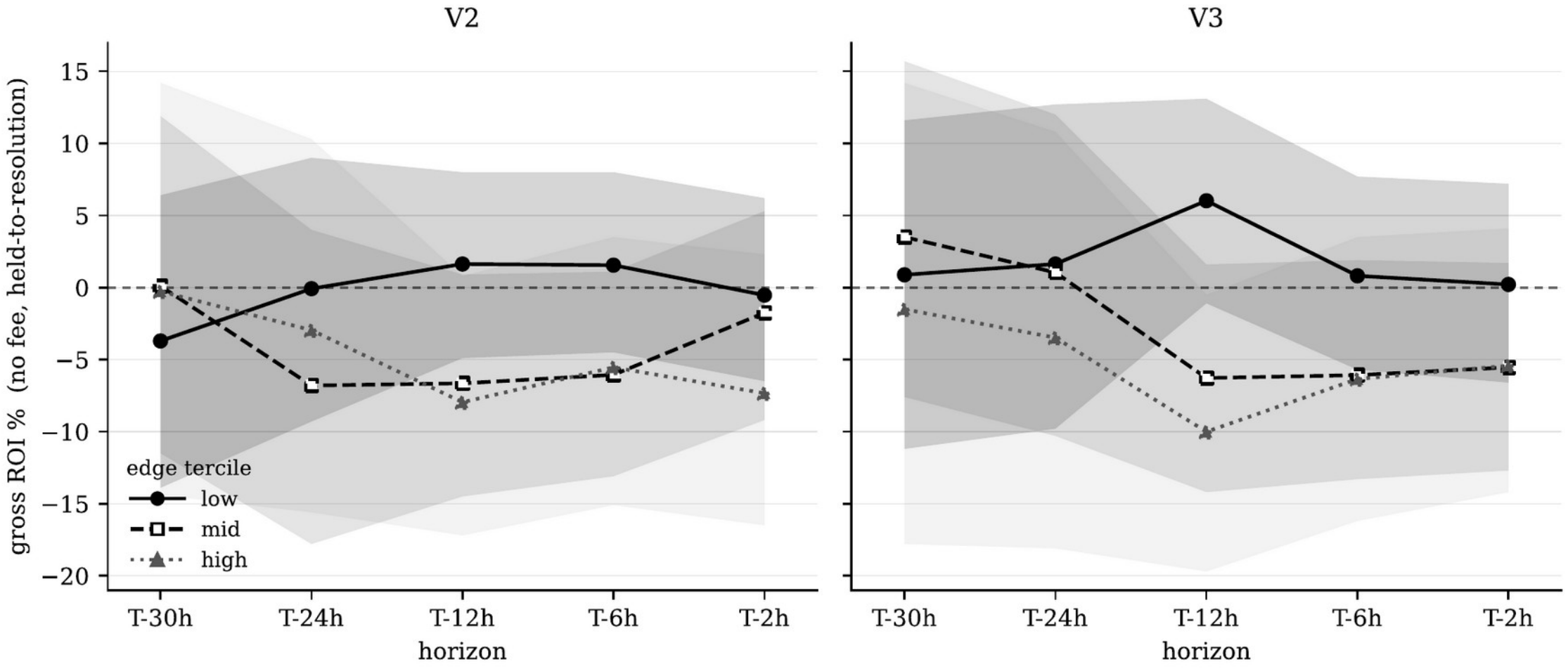

**Figure 3.** *Trading Grid by Horizon and Executable-Edge Tercile, Gross of Fees*

*Note.* Two panels, V2 and V3, five horizons by three terciles, with 95% bootstrap bands. All thirty cells are in EC Table S14.

Alt text: Two panels of gross returns with 95% bands for five horizons and three edge terciles; every band crosses or lies below zero, and returns tend to fall from the low-edge to the high-edge tercile.

The gross return falls from the low-edge to the high-edge tercile in 9 of 10 horizon groups. The groups share most matches, so this is one pattern seen repeatedly; it is what the extremization of §4.2 would lead one to expect, since the largest disagreements come where the model’s probabilities are most inflated.

Recalibration does not produce a detectable edge. With each probability passed through a Platt map refitted daily on matches already resolved, from 9 May, no cell is significantly above zero and most of the tercile gradient disappears (5 of 10 groups against 9 of 10). Across the sensitivity runs three cells clear zero, two at the earliest horizons, which are upper bounds, and one on the boundary of significance (EC S6). A deliberately generous maker idealization that fills at the mid with no fee returns +0.3% to +2.1% when posting and closing at the mid, but it ignores capacity and adverse selection (EC S8). I find no tradable edge on either side of the book at the power this sample allows.

### 4.6 Comparison with bookmaker closing lines

Closing lines from the public tennis-data record cover the main ATP and WTA tours, while my sample is mostly Challenger and ITF. The intersection is 220 of the 5,498 calibration markets (4.0%), in practice main-tour ATP. On that slice the mid tracks the line closely: against the Betfair Exchange line, with the margin removed, the slope is $0.997 \pm 0.007$ with an intercept indistinguishable from zero. Where the two prices differ, the line is better: in a horse race on the outcome the bookmaker’s coefficient is positive and significant and the market’s is not, and the market’s AUC is below the bookmaker’s by 0.009 to 0.010 (EC S8). The slice is where bookmakers are strongest, so none of this carries over to the Challenger and ITF markets of the main results.

## 5. Discussion

### 5.1 Interpreting the gap between price and outcome

With the current mid controlled, the model’s probability predicts part of where the price goes a day before play (§4.3), yet once a book has formed no contribution to the outcome is detected (§4.4). Anticipating the price, the usual practitioner proxy for an edge, and predicting the outcome come apart here.

One interpretation consistent with these results, though not tested directly, runs through calibration. An overconfident forecast disagrees with the market a lot almost by construction.

Part of it may be signal the price partly follows, hence the positive coefficient on the price; the rest is scale distortion the outcomes do not follow, hence losses where the model is most sure of itself. Removing the scale error does not produce a detectable edge, and what remains is the ranking deficit, which no monotone map can repair: the model is less wrong about who will win than about how sure to be. Work on Polymarket points the same way from other angles: execution rather than detection limits arbitrage in NBA markets (Yang et al., 2026), and execution rather than information separates winning traders from losing ones (Vedova, 2026).

## 5.2 Two inexpensive checks

Two checks caught the two false findings I made along the way. The first is the specification control of §4.3: regressing the future price or the outcome on the model’s disagreement with the price, without the price itself, puts on the right-hand side the negative of a variable that dominates the left, and if the model knows nothing and the two forecasts have equal variance the coefficient is exactly $-1/2$, whatever their correlation. The second is an as-of audit of features. A running statistic stored in a table updated as results arrive can attach a match’s own outcome to the row meant to predict it; in my catalog the stored rating equals its final-scan value in 94.9% of markets. The audit regresses the change in a feature between a player’s consecutive appearances on the result of the earlier appearance and, separately, of the later one; a causal feature loads on the earlier, a contaminated one on the later. In the catalog the later-match coefficient was +25 rating points ($p < 10^{-16}$) and the earlier one indistinguishable from zero, while the same column read at the moment the live system used it passed with the loadings exchanged. Both failures are silent. I do not conclude that published edges against market prices are wrong, only that the usual report does not show whether they survive these checks.

### 5.3 Scope, limitations and one open case

The result covers one venue, one sport and one stretch of the season, late April to mid-June 2026, so tier and seasonal effects cannot be separated from venue effects. The day-out deviation of the market and the one positive cell of the sensitivity grids both concentrate in the second half of the window (EC S5–S6). Polymarket is an order book with a taker fee and no market maker of last resort, so nothing here transfers automatically to a bookmaker. The models use pre-match features only, so the result says nothing about models built on injury news or in-play state. The returns are paper trades, and with every market fee-bearing there is no within-sample control for the fee.

One case stays open. On the 183 markets already quoted a day before play, the rebuild’s coefficient in the outcome test is +0.810 ($p = 0.010$), and a backtest assuming its forecast was available by then returns +24.8% gross ([+4.7, +44.6], 123 trades). I do not read this as an edge, for three reasons. The rebuild’s forecasts carry no timestamp, so the backtest is an upper bound. Adding the rebuild to the price brings no out-of-sample gain on those markets ($\Delta LL$ −0.015, [−0.043, +0.009]). And where their book is tight the price itself barely discriminates (out-of-sample AUC 0.574), so the rebuild beats a weak price on a small sample rather than a formed market (EC S7). Settling the case needs a calibrated model whose forecasts are timestamped when they are made.

The rebuild’s training data end in December 2023, which works against it, and 36 markets are claimed by two ledger rows whose probabilities differ, which limits how much weight it can carry as a control (EC S1). Finally, treating the mid as the market’s probability is standard but not innocuous when beliefs differ (Manski, 2006).

### 5.4 Managerial implications

For traders and model builders, a model’s disagreement with a market price is not yet an opportunity. Before capital is committed it should be tested with the current price controlled, or by an encompassing test on the outcome run in the logit, and the model’s calibration should be compared with its noise floor. Returns, if used as evidence, should be computed at executable quotes held to resolution, gross and net, with intervals and the power of the test: a grid of the size studied here cannot tell an edge of about 5% from none. Any feature drawn from a running table should be audited as of the moment of use, a simple regression check that here removed a false result.

For platforms, and for anyone who uses prediction-market prices as probabilities, the quoted mid of a young market is not a probability until the book has formed. Before anyone trades, many markets show a placeholder quote whose mid carries no information about the outcome (an out-of-sample AUC of 0.509 at first scan, §4.4). Anyone who reads such mids as probabilities, or scores models against them, should restrict attention to formed books, for example by a spread threshold such as the 0.05 used here. A platform could make this easier by flagging markets without a formed book rather than displaying their mid as a probability. These recommendations rest on one venue and one sample.

## 6. Conclusions

On Polymarket tennis between late April and mid-June 2026, mostly at Challenger and ITF level, a model’s disagreement with the market price was not evidence that the price was wrong. Calibration of the market’s pre-match prices is not rejected, the live ensembles that disagreed with them were overconfident, and a calibrated rebuild still ranked matches worse than the market. The models predicted part of the price’s movement mostly before an order book had formed; once it had, no added information about the outcome was detected, and no taker strategy built on their disagreement earned a gross return significantly above zero, within the limited power of the grid. What remains open is the mechanism behind the market’s accuracy, whether a maker strategy is viable once fills are modelled, and whether a calibrated model with timestamped forecasts can beat the thin market a day before play.

# Declarations

**Competing interests.** The author declares no competing interests. No position was taken on any market analysed: every return reported here is counterfactual.

**Data availability statement.** Market data were collected from Polymarket’s public endpoints, and the prediction logs are the author’s own measurements. The historical match record behind the models derives from Sackmann’s (2026) tennis databases, no longer publicly available, supplemented by public ESPN result feeds and TennisExplorer listings. Bookmaker closing lines from the public tennis-data record are used only in §4.6. A replication package with the analysis code, the derived data behind every table and figure and a provenance record linking each reported number to its source will be deposited in a public repository on publication, under the licences of the original sources.

# References

Abinzano, I., Muga, L., & Santamaria, R. (2019). Hidden power of trading activity: The FLB in tennis betting exchanges. *Journal of Sports Economics*, *20*(2), 261–285. https://doi.org/10.1177/1527002517731875

Berg, J. E., Nelson, F. D., & Rietz, T. A. (2008). Prediction market accuracy in the long run. *International Journal of Forecasting*, *24*(2), 285–300.

Cameron, A. C., Gelbach, J. B., & Miller, D. L. (2011). Robust inference with multiway clustering. *Journal of Business & Economic Statistics*, *29*(2), 238–249.

Chong, Y. Y., & Hendry, D. F. (1986). Econometric evaluation of linear macro-economic models. *Review of Economic Studies*, *53*(4), 671–690.

Clegg, L., & Cartlidge, J. (2024). *Not feeling the buzz: Correction study of mispricing and inefficiency in online sportsbooks* (Version 4) [Preprint]. arXiv. https://arxiv.org/abs/2306.01740v4

Clegg, L., & Cartlidge, J. (2025). *Intransitive player dominance and market inefficiency in tennis forecasting: A graph neural network approach* (Version 1) [Preprint]. arXiv. https://arxiv.org/abs/2510.20454v1

Clegg, L., & Cartlidge, J. (2026). *Capturing intransitive dominance in tennis forecasting: A graph neural network approach* (Version 2) [Preprint]. arXiv. https://arxiv.org/abs/2510.20454v2

Clements, M. P., & Harvey, D. I. (2011). Combining probability forecasts. *International Journal of Forecasting*, *27*(2), 208–223.

Dubach, P. D. (2026). *The anatomy of a decentralized prediction market: Microstructure evidence from the Polymarket order book* [Preprint]. arXiv. https://arxiv.org/abs/2604.24366

Fair, R. C., & Shiller, R. J. (1990). Comparing information in forecasts from econometric models. *American Economic Review*, *80*(3), 375–389.

Forrest, D., Goddard, J., & Simmons, R. (2005). Odds-setters as forecasters: The case of English football. *International Journal of Forecasting*, *21*(3), 551–564.

Hubáček, O., & Šír, G. (2023). Beating the market with a bad predictive model. *International Journal of Forecasting*, *39*(2), 691–719.

Hubáček, O., Šourek, G., & Železný, F. (2019). Exploiting sports-betting market using machine learning. *International Journal of Forecasting*, *35*(2), 783–796.

Kamstra, M., & Kennedy, P. (1998). Combining qualitative forecasts using logit. *International Journal of Forecasting*, *14*(1), 83–93.

Kaunitz, L., Zhong, S., & Kreiner, J. (2017). *Beating the bookies with their own numbers – and how the online sports betting market is rigged* [Preprint]. arXiv. https://arxiv.org/abs/1710.02824

Kovalchik, S. A. (2016). Searching for the GOAT of tennis win prediction. *Journal of Quantitative Analysis in Sports*, *12*(3), 127–138.

Lahvička, J. (2014). What causes the favourite-longshot bias? Further evidence from tennis. *Applied Economics Letters*, *21*(2), 90–92.

Le, N. A. (2026). *Decomposing crowd wisdom: Domain-specific calibration dynamics in prediction markets* [Preprint]. arXiv. https://arxiv.org/abs/2602.19520

Manski, C. F. (2006). Interpreting the predictions of prediction markets. *Economics Letters*, *91*(3), 425–429.

Moshrefi, N. (2026). *Prices, probabilities, and parlays: Systematic bias in sports prediction markets* [Preprint]. arXiv. https://arxiv.org/abs/2607.14430

Platt, J. C. (1999). Probabilistic outputs for support vector machines and comparisons to regularized likelihood methods. In A. J. Smola, P. Bartlett, B. Schölkopf, & D. Schuurmans (Eds.), *Advances in large margin classifiers* (pp. 61–74). MIT Press.

Polymarket. (2026). *Trading fees* and *Maker rebates program* [Help Center articles]. Retrieved July 2026, from https://help.polymarket.com

Ramirez, P., Reade, J. J., & Singleton, C. (2023). Betting on a buzz: Mispricing and inefficiency in online sportsbooks. *International Journal of Forecasting*, *39*(3), 1413–1423.

Reichenbach, F., & Walther, M. (2025). *Exploring decentralized prediction markets: Accuracy, skill, and bias on Polymarket* (SSRN Working Paper No. 5910522). https://ssrn.com/abstract=5910522

Rybaltowski, M. (2026, March 27). As Polymarket adjusts fees on sports, debate on zero-fee commissions rages on. *iGaming Business*. https://igamingbusiness.com/prediction-markets/polymarket-sports-fee-hike-2026/

Sackmann, J. (2026). *Tennis databases: ATP and WTA results, rankings, and statistics* [Data set]. GitHub repositories tennis_atp and tennis_wta, https://github.com/JeffSackmann, not publicly available as of October 2026. Licensed CC BY-NC-SA 4.0.

Spiegelhalter, D. J. (1986). Probabilistic prediction in patient management and clinical trials. *Statistics in Medicine*, *5*(5), 421–433.

Tsang, K. P., & Yang, Z. (2026). *The anatomy of a blockchain prediction market: Polymarket in the 2024 U.S. presidential election* [Preprint]. arXiv. https://arxiv.org/abs/2603.03136

Vedova, J. (2026). *Who profits from prediction markets? Execution, not information* (SSRN Working Paper No. 6191618). https://ssrn.com/abstract=6191618

Walsh, C., & Joshi, A. (2024). Machine learning for sports betting: Should model selection be based on accuracy or calibration? *Machine Learning with Applications*, *16*, Article 100539.

Wolfers, J., & Zitzewitz, E. (2004). Prediction markets. *Journal of Economic Perspectives*, *18*(2), 107–126.

Wunderlich, F., & Memmert, D. (2020). Are betting returns a useful measure of accuracy in (sports) forecasting? *International Journal of Forecasting*, *36*(2), 713–722.

Yang, J., Cheng, G., & Zou, H. (2026). *Arbitrage analysis in Polymarket NBA markets* [Preprint]. arXiv. https://arxiv.org/abs/2605.00864

# Electronic Companion to “Model Edge or Model Miscalibration? A Prospective Test on Polymarket Tennis”

## S0. Data and inference details

**Coverage.** The collector has one outage of roughly 29 hours on 13–14 May 2026, which no analysis window enters. The catalog’s tour field is empty for 3,827 of the 5,874 resolved records, so the data do not support a split by men’s and women’s tours and none is reported.

**Regression samples.** The horizon regressions of §4.3 are fit on 1,045 to 1,994 observations per horizon. They need a mid and a model probability but not a resolved outcome, since the dependent variable is a price, and, following the source scripts, they apply no walkover filter and no liquidity threshold. The model probability is the first non-missing logged scan; for V3 this is also the only pass free of out-of-range values. Later V3 scans emit probabilities outside the unit interval, with eight markets carrying a last-scan value between 1.45 and 1.83; the first scan lies between 0.45 and 0.93 for those markets, and no analysis sample contains an out-of-range value.

**Clustering.** Every positive coefficient in §4.3 is refit with standard errors clustered on tournament, on player (two-way for the player pair) and on both. All estimators converge in all sixteen cells reported. Of the fourteen coefficients significant under the homoskedastic estimator, thirteen remain significant under all three cluster forms. The exception is the rebuild’s coefficient in the tight stratum at T-24h, with $p = 0.079$ clustered on player, 0.110 on tournament and 0.109 two-way, on 15 tournaments. Tournaments are the binding dimension, with 15 to 55 clusters against 76 to 728 players, so the main text quotes the tournament-clustered figure wherever a coefficient carries weight.

**The rebuild.** Two configurations were evaluated on the held-out periods, catboost_wide and a leaner structural variant; the market comparison uses catboost_wide. All six pairwise intersections of the four time partitions are empty under a match-identity proxy, and their date ranges are strictly ordered.

**Clipping.** Probabilities enter the outcome tests clipped to [0.01, 0.99]. Clipping at [0.005, 0.995] instead changes no model coefficient by more than $1.1 \times 10^{-4}$ and no significance verdict.

## S1. Joining the rebuild to markets

V4’s prediction records identify a match only by a pointer into its training ledger; recovering that ledger lets me resolve the pointer for all 979 held-out matches (all 979 sit in the held-out period inside the Polymarket window, none in the earlier one) and match them to markets by player pair and date. The funnel is short enough to give in full: 979 predictions resolve to 979 named pairs, of which 558 find a unique market; one of those disagrees with the market’s own resolution on the winner and is dropped; a further 71 rows belong to 36 markets claimed by two ledger rows each and are set aside; 486 remain, 345 of them under an exact-date, full-name rule. The duplicates are the same match entered twice from different feeds. Keeping one row from each would raise the sample to 522, but the two rows carry probabilities differing by a median of 0.18 and by as much as 0.70: asked twice about one match, the rebuild answers differently. Its training partition ends in December 2023, so it prices 2026 matches with parameters two and a half years old. The winner check disagrees once in the 558 rows where it applies. I report that as a rate of outcome disagreement rather than as a false-match rate, because it is the weaker quantity of the two: a join can attach the wrong row with the winner still agreeing, and on the 72 rows where two ledger rows compete for one market, 71 would pass the check. Nor does it test the orientation of the model’s probability, which it never reads;

orientation rests on the ledger’s own player-order convention, verified against the outcome field on all 152,204 prediction rows. A beta calibrator fitted on the validation partition would have reached 0.0228; I report the uncalibrated series because that is what the comparison in §4.2 rests on.

## S2. The price regressions: thresholds, timing, the rebuild and the omitted-variable term

**Thresholds.** The split of §4.3 is not a property of the 0.05 cut. At a 0.02 threshold the tight-stratum contribution is 0.13% and 1.5%, at 0.10 it is 0.08% and 1.3%, and a three-way split locates the effect more precisely still: the middle band, spreads between 0.02 and 0.10, contributes 0.002% for V2 ($p = 0.96$) and 0.64% for V3 ($p = 0.31$), so what the wide stratum captures is quotes wider than 0.10 rather than quotes wider than 0.05.

**Timing.** The forecast is written once, a median of twenty hours before start, so on some markets it postdates the T-24h horizon and has seen part of the intervening day: 21% of the T-24h regression sample (221 of 1,047). Restricting to the 826 markets whose first scan precedes the horizon, the model coefficient rises to +0.184 (V3) and +0.127 (V2), with partial $r^2$ of 11.9% and 6.0%. I read the rise as evidence against contamination, with selection as an alternative reading: the restriction also selects markets deployed early, which belong to larger, longer-traded tournaments. The restriction sharpens the split rather than softening it: V2’s tight-stratum contribution falls to 0.03% ($p = 0.69$, $n = 485$).

**The rebuild.** The rebuild splits the same way with a larger residual. Pooled over its 183 markets the T-24h contribution is 14.6%: 24.1% where the book is wide ($n = 80$, $\beta = +0.609$, SE 0.123) and 5.6% where it is tight ($n = 103$, $\beta = +0.173$). The tight figure does not survive clustering (S0), so I do not read it as a residual contribution; by T-12h the tight-stratum figure is 1.3%. That three models place most of their day-out fit in the same stratum is consistent with a property of the market’s formation, though the three share a sport and much of a feature space. The rebuild’s T-30m coefficient is negative and indistinguishable from zero ($\beta = -0.017$). That column is near-tautological for any model, since the regressor is read half an hour before start and the dependent variable a quarter of an hour before it, with almost nothing left for a forecast to explain.

**The omitted-variable term.** Two channels drive the naive coefficient of specification C down as the match approaches: $\beta_{\text{model}}^{\text{B}}$ decays and stops offsetting the bias term, and $\delta$ grows more negative as the price variance rises. For V3 they contribute roughly three fifths and two fifths of the move. As the model term vanishes the naive coefficient tends to $\delta$, which would equal $-1/2$ if the model and the price had equal variance; it stops short because the models are extremized.

## S3. A tercile cut at T-6h

Sorting matches by edge magnitude at T-6h in a standalone fit run on the native sample of an older script (a different set of markets from the horizon regression of §4.3, not a subset of it), the model coefficient within the high-edge tercile is +0.021 (V2) and +0.008 (V3), matching the pooled T-6h values of +0.018 and +0.009: small and positive, consistent with the horse race. This is a different fit on a different sample, so it corroborates rather than measures. The model coefficient is between fifty and a hundred times smaller than the coefficient on the market price, so even among the matches where the model disagrees most, the disagreement buys almost no predictive content, but what little it buys is positive.

## S4. Prediction logs and the matched-sample funnel

signals_log covers 3,231 markets for V1, one row per market. The V2 and V3 shadow_log files hold 2,756 and 2,059 entries over 2,749 and 2,054 distinct markets. The per-scan shadow_history is a separate population under a different membership rule: 2,039 (V2) and 2,042 (V3) markets carry a logged prediction there, and it is shadow_history, not the entry logs, that is the base of the matching funnel. V1 enters the census only.

The two versions lose very different shares between the two logs, and the reason is a switch date rather than a rule of selection. 710 of V2’s 2,749 markets never reach shadow_history, against 12 of V3’s 2,054. V2 began writing to shadow_log on 16 April, seventeen days before the per-scan logger was turned on; that logger’s first record carries the same timestamp for both versions to the microsecond, because it is the same scan. All 710 markets present only in shadow_log have their first entry before the switch and none after it, and shadow_history is a strict subset of shadow_log throughout. The matched samples the two versions produce overlap on 1,918 of 1,921 and 1,925 markets, and their T-24h regression populations on 1,043 of 1,047 and 1,045, so the asymmetry is in the denominator and the versions are compared on very nearly the same set of matches.

The matched set is built from files alone: markets carrying a shadow prediction, intersected with markets carrying a resolved tracked-side observation. Of the 2,039 (V2) and 2,042 (V3) markets with a logged prediction, 76 and 75 are unresolved, leaving 1,963 and 1,967; of those, forty-two in each case carry no pre-start observation (thirty-nine carry no order book in the pivot at all, three only post-start ticks), leaving the matched 1,921 and 1,925. Keying the base on the first logged scan rather than the last returns the identical set at every step.

Two upstream artifacts are not preserved: the training tables of the live ensembles and V3’s own shadow_log, whose two counts above are carried from a dated census, while V2’s were recovered from version control and match it row for row. The per-scan shadow_history that makes the live results immune to look-ahead is intact, and model calibration is reported on the reconstruction the retained files reproduce.

## S5. Market calibration in detail

**Perturbations.** Twenty bins instead of ten move ECE10 within 0.0095–0.0188 (0.0099–0.0183 under quantile binning), anchors at 0, 0.25 and 0.5 hours before start give 0.0088, 0.0097 and 0.0090, and removing walkovers and retirements leaves $N = 5{,}485$ with ECE10 0.0095 and $Z = -0.42$ ($p = 0.67$).

**A day out: a diagnostic, not a deviation.** The Spiegelhalter test returns $Z = +3.00$ on 1,611 markets at T-24h ($p = 0.0027$) and +2.41 at T-30h; from T-12h it no longer rejects (Table S13). A positive $Z$ would say that early prices are too spread, favourites quoted too high and long shots too low. The day-out statistic rests on one price bin. The 66 markets quoted between 0.10 and 0.20 are 4.1% of the sample and supply 38.3% of the numerator, all of it from the 32 that fall in the second half of the window (the 34 in the first half contribute −0.33); without the bin, $Z = +1.98$ ($p = 0.047$). Those matches cannot be checked against an independent record, because the outcome feed available to me has a thirteen-day gap covering 37 of the 66, and the bin rule applies no walkover filter. Fitting the outcome on the logit of the mid gives the same picture on the 810 markets with a formed book a day out: a slope of 0.80 against one (clustered $p = 0.001$), but 0.88 in the first half of the window against 0.72 in the second, 0.86 on quotes at most about five minutes old against 0.75 on older ones, and a naive bet on the long shot at its ask returns +6.0% (95% CI [−4.4, +16.3]; Tables S4–S6). No deviation is claimed here either.

**Challenger.** Cutting T-24h by tier, tour and surface gives sixteen overlapping groups, of which three deviate at the 5% level; under a Bonferroni correction only Challenger survives, and only just ($Z = +2.97$, $p = 0.0030$ against a threshold of 0.003125, $n = 444$). It is not book quality under another name. Within Challenger the deviation lives where the book has formed ($Z = +2.695$ on the 102 markets quoted below 0.05, against +1.649 on the 342 wider ones), it survives removal of the 0.10–0.20 bin ($Z = +2.48$, $p = 0.013$), and the same cuts at the anchor produce no significant group at all. Time and tier are partly confounded, since the later half of the window loses its Masters and WTA-1000 events; within Challenger the statistic is +1.92 and +2.43 in the two halves. This is the only day-out deviation reported as a finding.

**Floor ratio, groups and tournaments.** At T-24h the calibration error is 1.13 times its own sampling floor, detectable rather than large. The floor ratio and the Spiegelhalter statistic do not order the horizons the same way: T-12h carries the highest ratio in Table S13 (1.33) on a statistic that does not reject ($p = 0.24$). The two measure different things, an unsigned bin-level average against a signed weighted test, and where they disagree I follow the test. Removing only the second-half part of the 0.10–0.20 bin leaves $Z = +1.85$ ($p = 0.064$).

Of the sixteen tier, tour and surface groups at T-24h, three deviate at the five per cent level: Challenger ($Z = +2.97$, $p = 0.0030$, $n = 444$), ATP (+2.24, $p = 0.025$, $n = 727$) and hard courts (+2.23, $p = 0.026$, $n = 101$). The sixteen are three overlapping partitions of the same 1,611 markets rather than sixteen independent tests, so a binomial count of expected false positives overstates the multiplicity. The surface labels would not carry the weight in any case. The catalog’s tour, level and surface fields are written by a single pipeline step that exits early on ITF, doubles and junior events, so all three are empty for the same 65.2% of records; within the T-24h cut the surface is unknown for 47.4% of markets, and the hard-court group rests on a field observed for half the sample. Across the sixteen groups the correlation between the share of markets quoted with a spread below 0.05 and $Z$ is −0.48: tier and book formation are confounded when groups are compared with one another, and no group with a nearly complete book deviates.

On the 1,167 non-Challenger markets the statistic is +1.82 ($p = 0.068$), pointing the same way without reaching significance, so the deviation is strongest on the lower tier rather than confined to it. The same cuts at the anchor give zero significant groups of sixteen.

Roland Garros reads as calibrated a day out ($Z = +0.38$ on 445 markets) while the tournaments running alongside it in the same fortnight do not (+2.88 on 390). The two groups differ at once in tier, in book quality (69% quoted below 0.05 against 28.5%) and in composition, with 107 of the 445 Roland Garros markets doubles rather than singles, so the contrast identifies nothing the tier and book cuts do not already carry.

## S6. The trading grid in detail

**Construction.** Table S14 gives all thirty cells. Terciles are cut on the realized executable edge within each version-by-horizon cell over executed trades. Since the edge is positive for every executed trade by construction, the terciles separate marginal edges from large ones, not winners from losers. Intervals come from 1,000 bootstrap replications over (payoff, stake) pairs. The thirty cells carry no multiplicity correction, which favours spurious positives; the canonical grid contains none. The grid is not cut by tier, since cells of sixty to seventy trades could not separate even a thirty per cent return from zero.

**Recalibration runs.** Warm-ups of 150 and 500 matches and a stricter rule for when a match counts as resolved give the same picture as the main recalibration run, which also leaves one cell significantly below zero. The one exception is the shortest warm-up, under which two cells clear zero, both at the two earliest horizons and so upper bounds (V3, T-30h high tercile, +27.8% on 173 trades; V3, T-24h low tercile, +15.1% on 203; Tables S7–S8).

**The boundary cell.** On the raw probabilities the later markets give one cell above zero, the low-edge tercile of V3 at T-12h, +7.7% ([+0.2, +15.3], 448 trades), and it recurs with the longer warm-up and the stricter resolution rule. It sits on the boundary, since a second bootstrap draw on the same trades gives [−0.1, +15.5], and against simply buying the long shot on the same markets the model’s choices add +5.6 points ([−10.5, +21.4]). Its return comes from its long-shot trades (+22.3% on 192), in a window in which long shots bought at T-12h on formed books returned +9.2% in the second half against −8.5% in the first, whether or not the model chose them. I do not read it as skill (Tables S10–S11).

**A fade rule on the day-out bin.** Buying the long shot in the 0.10–0.20 bin at T-24h, entering at the ask and holding to resolution, with no spread filter and no walkover filter, returns +71.5% gross on 66 markets. Those are the markets carrying 38% of the statistic the rule is supposed to exploit, and S5 declines to report a deviation that rests on them, so a return computed on the same markets counts that statistic a second time rather than testing it. Applied to each half of the window the rule gives −25.1% ($n = 34$, [−84.5, +44.9]) and +174.2% ($n = 32$, [+68.1, +285.2]), and in the first half no bin deviates significantly at all, so the rule cannot be formed there; the second-half figure is a statement about the window the bin was chosen in. I record the exercise because a reader running the same cut would find the same number. Applied instead to every formed book a day out, buying the long shot returns the +6.0% of S5, with an interval covering zero.

## S7. The rebuild a day out

The rebuild behaves like the live ensembles once the book has formed. In the encompassing test of §4.4 its coefficient on formed books is +0.027 at T-6h and +0.026 at T0 (clustered $p = 0.882$ and 0.895), and adding it slightly worsens out-of-sample log-loss. A day out the picture is less clear, and it is the one case left open. On the 183 markets already quoted at T-24h its coefficient is +0.810 ($p = 0.010$, 19 tournaments), and a backtest of the grid that assumes its offline forecast was available by then returns +24.8% gross ([+4.7, +44.6], 123 trades; Tables S2 and S9). On the strict join the interval covers zero ([−0.9, +51.0]), and from T-12h to T-2h the same backtest returns +2.5% to +4.3% with intervals covering zero.

Three things keep me from reading this as an edge. The forecast carries no timestamp, so its availability a day out is assumed rather than observed, and the backtest is an upper bound. Adding the rebuild brings no out-of-sample gain on those markets ($\Delta LL$ −0.015, [−0.043, +0.009]). And on the 103 of them with a tight book, where its coefficient is +0.834, the price itself barely discriminates, with an out-of-sample AUC of 0.574 against 0.713 on V2’s formed books a day out; there the rebuild beats a weak price on a small sample rather than a formed market. The case sits where §4.3 found the price least settled and the models’ contribution largest, and settling it needs a model whose forecasts are timestamped when they are made.

# S8. Further detail on the main-text results

This section gives detail that the main text summarises, section by section.

## S8.1 Related work

Prediction markets aggregate dispersed information (Wolfers & Zitzewitz, 2004) and forecast well in the long run (Berg et al., 2008). In sport they compete with betting odds and tipsters (Spann & Skiera, 2009), bookmakers’ odds match a rich statistical model of football results (Forrest et al., 2005), and turning odds into probabilities is itself a forecasting choice (Shin, 1993; Štrumbelj, 2014). For tennis, McHale and Morton (2011) model match outcomes, Kovalchik (2016) finds a bookmaker consensus ahead of eleven statistical and rating-based models, and Easton and Uylangco (2010) find in-play prices highly efficient. The favourite–longshot bias in tennis betting is stronger in matches between lower-ranked players (Lahvička, 2014), and on betting exchanges it varies with trading activity (Abinzano et al., 2019).

Polymarket’s prices track realized frequencies and slightly outperform bookmaker odds (Reichenbach & Walther, 2025), with calibration that depends on the domain (Le, 2026); on Kalshi, prices are more accurate near closing (Bürgi et al., 2025) and the calibration of sports contracts varies with time to expiry (Moshrefi, 2026). Work finding noise trading and wash trading on Polymarket (Clinton & Huang, 2025; Sirolly et al., 2025) concerns political markets rather than calibration. What is missing is a calibration test of a sports prediction market on the same sample as a purpose-built model that claims to beat it, with predictions logged before outcomes.

A parallel literature, following Dixon and Coles (1997), asks whether models can beat betting prices, with reported profits against outlier bookmakers (Kaunitz et al., 2017) and on basketball (Hubáček et al., 2019) and efficiency varying across bookmakers and leagues (Angelini & De Angelis, 2019). For tennis, Wilkens (2021) finds that the market is not reliably beaten. Hubáček and Šír (2023) show that an inferior model can profit from a bookmaker’s biases and the taker’s structural advantage, premises an order book with a taker fee removes, and returns are a weak basis for such claims in any case (Wunderlich & Memmert, 2020). A tennis strategy built on Wikipedia page views reported sustained returns (Ramirez et al., 2023) until a replication traced much of the profit to one bet at erroneous odds (Clegg & Cartlidge, 2024), and a graph-neural-network study that first reported returns against Pinnacle (Clegg & Cartlidge, 2025) found in its revision that Pinnacle’s odds encompass the model (Clegg & Cartlidge, 2026). Model miscalibration is rarely considered as an alternative explanation of an edge; Walsh and Joshi (2024), who argue for selecting betting models on calibration rather than accuracy, come closest.

Whether one forecast contains the information in another is the question of forecast encompassing (Chong & Hendry, 1986). Fair and Shiller (1990) regress the realized value on both forecasts, Harvey et al. (1998) give tests robust to non-normal errors, Kamstra and Kennedy (1998) combine probability forecasts of binary events through a logit regression, and Clements and Harvey (2011) show that the verdict can depend on the form of the combination. The price regressions of §4.3 are Fair–Shiller regressions with the pre-start price as the target, and the outcome test of §4.4 is a logit combination in the form of Kamstra and Kennedy (1998), the form Clegg and Cartlidge (2026) use against Pinnacle.

## S8.2 Calibration of the market (§4.1)

At T0 calibration of the tracked-side mid is not rejected (Figure 1, Table 2). ECE10 is 0.0088 over $N = 5,498$ markets, and the Spiegelhalter test gives $Z = -0.27$ ($p = 0.79$). Against its null floor the market sits at 0.63, at the 6.8th percentile of the simulated distribution, either an ordinary one-in-fifteen draw or a sign that the null, which treats matches as independent, is too wide; I do not lean on the ratio. The result holds with twenty bins, with quantile bins, with the anchor moved up to half an hour before start and without walkovers and retirements (Section S5). Nor is there a detectable favourite–longshot bias, which in tennis betting is strongest in matches between lower-ranked players (Lahvička, 2014), the bulk of this sample: the two extreme bins deviate in its direction, by −0.0037 and +0.0245, but the interval on each observed frequency covers the mean forecast.

A day out the Spiegelhalter test rejects ($Z = +3.00$ on 1,611 markets, $p = 0.0027$), and from T-12h on it no longer does. The day-out statistic is carried largely by 66 markets in one price bin, 4.1% of the sample supplying 38.3% of the numerator, and 37 of them fall in a thirteen-day gap of the independent outcome feed I could check them against, so I report it as a diagnostic rather than a deviation. Section S5 gives it in full, together with the one day-out subgroup, Challenger events, that survives a Bonferroni correction.

## S8.3 Calibration and ranking of the models (§4.2)

The distortion is one of scale, not of order. Platt (1999) scaling fitted in-sample, an upper bound on what it could achieve out of sample, brings both models to market-level calibration, with slope 0.393 and ECE10 0.0258 for V2 and slope 0.391 and ECE10 0.0182 for V3, slopes that mark an overconfident forecast. A monotone map cannot change the ranking, though, and the ranking is where the gap is: first-scan AUC is 0.638 for V2 and 0.627 for V3, against the market’s 0.738 and 0.739. The models even rank worse than their own rating input; on the 1,540 matches V3 shares with the Elo baseline of §4.1, the baseline is ahead by +0.048 ([+0.023, +0.073]).

The gap is not a matter of when each side is read. Re-read at each model’s first-scan timestamp (median lag 68 seconds), where the book is tight at that moment (spread at most 0.02, $n = 320$ and 322), the market’s AUC is 0.719 and 0.723, indistinguishable from its value at the anchor. On two thirds of the matched sample there is no price yet when the model writes: the median spread then is 0.55, and such a placeholder mid has an AUC of 0.506. Within bands of book quality the model trails the market in all six bands with a real book, significantly in four (Table S12).

The rebuild is consistent with the calibration error belonging to the live pipeline rather than to the model class. V4 reaches an ECE10 of 0.0277 on its held-out period inside the Polymarket window, at 0.84 of its null floor, and a beta calibrator (Kull et al., 2017) moves it only to 0.0228. The Spiegelhalter test does not reject it ($Z = 1.87$, $p = 0.062$; $Z = 1.71$, $p = 0.087$ on the earlier held-out period), although both statistics are positive, a residual overconfidence.

Which change did the work the rebuild cannot show: it differs from the live ensembles in learner, ledger, splits and features at once, and I ran no ablation.

On the market’s own matches the rebuild is calibrated and still ranks worse (Table 3; Figure S1). On the 486 joined matches V4’s ECE10 of 0.0398 is at 0.88 of its floor and the market’s 0.0590 at 1.27, and the Spiegelhalter test rejects neither ($Z = +0.86$ and $-0.12$); the paired difference of +0.019 has an interval of [−0.024, +0.048] and reverses under twenty bins, so the claim is only that the rebuild is calibrated. Its AUC is 0.670 against the market’s 0.735, a paired difference of −0.065 ([−0.104, −0.027]), −0.082 on the strict join and −0.057 ([−0.093, −0.020]) with the market read six hours out; Brier scores order the same way. The comparison is with real prices, since 482 of the 486 markets are quoted with a spread below 0.05 at the anchor. The gap comes mostly from markets first quoted less than a day before the match: on the 183 already quoted a day before it is −0.029, with an interval covering zero. Calibration is therefore necessary but not sufficient, the point of Walsh and Joshi (2024) made on a model that is already calibrated. The joined sample comes mostly from WTA 125 and Challenger events, so the result is established there and not automatically on the main tour.

## S8.4 The price regressions (§4.3)

With the model’s disagreement controlled (specification D), the coefficient on the current mid is flat at one across the horizons: 1.009, 1.010, 0.999, 0.998 and 1.001 for V2 and 1.032, 1.009, 0.998, 0.997 and 1.001 for V3, from T-24h to T-30m. I report a slope indistinguishable from one rather than unbiasedness, which would also need a zero intercept and a joint test I do not run.

The day-out share comes from books that have not formed. The share of markets quoted with a spread below 0.05 rises from 58% at T-24h to 91% at T-12h and 97% at T-6h, so a day out 42% are still quoted by placeholders. Refitting at T-24h within the two strata splits the peak. Where the book is tight ($n = 610$ and 611) the model adds 0.13% for V2 ($\beta = +0.0099$, SE 0.0114, $p = 0.38$) and 1.7% for V3 ($\beta = +0.0386$, SE 0.0119, $p = 0.001$; $p = 0.025$ clustered on tournament); where it is wide ($n = 437$ and 434) it adds 14.2% and 18.1%. The coefficient itself falls by factors of thirteen and four from the pooled sample to the tight stratum, so the split is not an artifact of smaller residual variance, and it does not depend on the 0.05 cut, on forecasts written after the horizon, or on the model: the rebuild splits the same way (Section S2). The strata separate market states, not randomized conditions, so I read the split descriptively.

Nor is the wide-stratum share specific to the model. Substituting the first-scan Elo probability for the ensemble’s, the rating explains 36.3% of the remaining variance in the wide stratum ($\beta = +0.590$, SE 0.038, $n = 418$), twice V3’s figure, and 0.10% in the tight one ($\beta = +0.016$, SE 0.023, $p = 0.48$, $n = 513$). The wide stratum measures how far any outside probability sits from a mid pinned near one half. Where the book works, the coefficient on the mid a day out is already 0.992 and 0.972, and the two ensembles add little to the price; V2 adds nothing.

The naive specification gives the opposite sign. Regressing the pre-start price on the edge without the current mid (specification C) yields a coefficient that is negative and grows toward the start, from −0.077 at T-24h to −0.341 at T-30m for V3. This is omitted-variable bias, and it can be computed exactly.

In equation (3) of the main text, $\delta = \mathrm{Cov}(p^{(h)}, e)/\mathrm{Var}(e)$, and $\delta$ is negative whenever $\mathrm{Cov}(p^{(h)}, \hat{p}) < \mathrm{Var}(p^{(h)})$, which holds at every horizon here. Recovered from the estimates, $\delta$ runs from −0.144 (V2) and −0.230 (V3) at T-24h to −0.346 (V3) at T-30m. For V2 at T-24h, $0.124 + 1.009 \cdot (-0.144) = -0.021$, which is the observed coefficient and is itself indistinguishable from zero ($p = 0.51$). The naive coefficient falls toward the start because the model term decays and $\delta$ grows more negative (Section S2). A negative edge coefficient therefore measures the omission of the current price, not a market bias against the model.

## S8.5 Trading (§4.5)

Recalibration does not produce a detectable edge. With each probability passed through a Platt map refitted daily on matches already resolved, from 9 May, when 300 such matches had accumulated, the mean disagreement with the mid shrinks by 17 to 32 per cent, no cell is significantly above zero and most of the tercile gradient disappears (5 of 10 groups against 9 of 10). The cells carry no multiplicity correction, and across the sensitivity runs three clear zero: two at the earliest horizons, which are upper bounds, and one on the boundary of significance; Section S6 explains why I do not read them as skill.

The only positive numbers come from a deliberately generous maker idealization that fills at the mid with no fee: posting and closing at the mid returns +0.3% to +2.1%, above zero in 9 of 10 cells, while posting and holding to resolution does not clear zero. The idealization fails on capacity, since visible depth caps volume near $492k per month, and on adverse selection, since the quotes that fill most readily are those most likely to be taken by someone better informed. I claim no tradable edge on either side of the book.

## S8.6 Bookmaker closing lines (§4.6)

Whether the market aggregates information or simply passes on a bookmaker’s price can be checked in my data, but only narrowly. Closing lines from the public tennis-data record cover the main ATP and WTA tours, while my sample is mostly Challenger and ITF. The intersection is 220 of the 5,498 calibration markets (4.0%) and 201 of each matched sample, and since the WTA file stops on 1 March, what remains is main-tour ATP.

On that slice the mid is the line. Regressing the T0 mid on the closing probability with the margin removed gives correlations of 0.991 to 0.995 and $R^2$ of 0.98 to 0.99. Against the Betfair Exchange line, the one with the smallest margin, the slope is $0.997 \pm 0.007$ with an intercept indistinguishable from zero; the margin is removed three ways, raw, proportional and Shin (1993). Where the two prices differ, the line is better. With both in a horse race on the outcome, the bookmaker’s coefficient is positive and significant ($t$ from +2.38 to +2.76, partial $r^2$ of 2.5% to 3.7%) and the market’s is negative and not significant, and the market’s AUC is below the bookmaker’s by 0.009 to 0.010, with intervals excluding zero in all three comparisons. Against the models the ordering is the familiar one: the cross-book average out-ranks V2 by 0.058 and V3 by 0.036, neither clearing zero at $n = 201$.

The slice is 4% of the sample and the segment where bookmakers are strongest, so none of this carries over to the Challenger and ITF markets where the main results live. Reichenbach and Walther (2025) find that Polymarket slightly outperforms bookmaker odds; on these 220 matches it does not, which is a direction rather than a refutation.

## S8.7 Further limitations (§5.3)

The returns are paper trades, with fills assumed at the top of book and positions held to resolution at flat stakes, which matters most for the maker branch, whose whole advantage lies in an assumed fill. Every market in the sample is fee-bearing, so there is no within-sample control for the fee, one reason returns are reported gross. The outcome tests of §4.4 and the recalibrated grid of §4.5 were added after the main analysis; for two follow-up checks I wrote down how each outcome would be reported before computing it.

The rebuild has two further limits: its training data end in December 2023, which works against it, and 36 markets are claimed by two ledger rows whose probabilities differ by a median of 0.18, which limits how much weight it can carry as a control (Section S1). In the live record, later scans of V3 emit probabilities above one for eight markets, never in the first scan used throughout, and two upstream files of the live system are not preserved (Section S4); the per-scan log that carries the prospective results is intact. Finally, treating the mid as the market’s probability is standard but not innocuous when beliefs differ (Manski, 2006).

## References

Abinzano, I., Muga, L., & Santamaria, R. (2019). Hidden power of trading activity: The FLB in tennis betting exchanges. *Journal of Sports Economics*, *20*(2), 261–285. https://doi.org/10.1177/1527002517731875

Angelini, G., & De Angelis, L. (2019). Efficiency of online football betting markets. *International Journal of Forecasting*, *35*(2), 712–721.

Berg, J. E., Nelson, F. D., & Rietz, T. A. (2008). Prediction market accuracy in the long run. *International Journal of Forecasting*, *24*(2), 285–300.

Bürgi, C., Deng, W., & Whelan, K. (2025). *Makers and takers: The economics of the Kalshi prediction market* (CEPR Discussion Paper No. 20631). Centre for Economic Policy Research.

Chong, Y. Y., & Hendry, D. F. (1986). Econometric evaluation of linear macro-economic models. *Review of Economic Studies*, *53*(4), 671–690.

Clegg, L., & Cartlidge, J. (2024). *Not feeling the buzz: Correction study of mispricing and inefficiency in online sportsbooks* (Version 4) [Preprint]. arXiv. https://arxiv.org/abs/2306.01740v4

Clegg, L., & Cartlidge, J. (2025). *Intransitive player dominance and market inefficiency in tennis forecasting: A graph neural network approach* (Version 1) [Preprint]. arXiv. https://arxiv.org/abs/2510.20454v1

Clegg, L., & Cartlidge, J. (2026). *Capturing intransitive dominance in tennis forecasting: A graph neural network approach* (Version 2) [Preprint]. arXiv. https://arxiv.org/abs/2510.20454v2

Clements, M. P., & Harvey, D. I. (2011). Combining probability forecasts. *International Journal of Forecasting*, *27*(2), 208–223.

Clinton, J. D., & Huang, T. (2025). *Prediction markets? The accuracy and efficiency of $2.4 billion in the 2024 presidential election* (Version 1) [Preprint]. SocArXiv. https://doi.org/10.31235/osf.io/d5yx2_v1

Dixon, M. J., & Coles, S. G. (1997). Modelling association football scores and inefficiencies in the football betting market. *Journal of the Royal Statistical Society: Series C*, *46*(2), 265–280.

Easton, S., & Uylangco, K. (2010). Forecasting outcomes in tennis matches using within-match betting markets. *International Journal of Forecasting*, *26*(3), 564–575.

Fair, R. C., & Shiller, R. J. (1990). Comparing information in forecasts from econometric models. *American Economic Review*, *80*(3), 375–389.

Forrest, D., Goddard, J., & Simmons, R. (2005). Odds-setters as forecasters: The case of English football. *International Journal of Forecasting*, *21*(3), 551–564.

Hubáček, O., & Šír, G. (2023). Beating the market with a bad predictive model. *International Journal of Forecasting*, *39*(2), 691–719.

Hubáček, O., Šourek, G., & Železný, F. (2019). Exploiting sports-betting market using machine learning. *International Journal of Forecasting*, *35*(2), 783–796.

Kamstra, M., & Kennedy, P. (1998). Combining qualitative forecasts using logit. *International Journal of Forecasting*, *14*(1), 83–93.

Kaunitz, L., Zhong, S., & Kreiner, J. (2017). *Beating the bookies with their own numbers – and how the online sports betting market is rigged* [Preprint]. arXiv. https://arxiv.org/abs/1710.02824

Kovalchik, S. A. (2016). Searching for the GOAT of tennis win prediction. *Journal of Quantitative Analysis in Sports*, *12*(3), 127–138.

Kull, M., Silva Filho, T., & Flach, P. (2017). Beta calibration: A well-founded and easily implemented improvement on logistic calibration for binary classifiers. In *Proceedings of the 20th International Conference on Artificial Intelligence and Statistics* (PMLR 54, pp. 623–631).

Lahvička, J. (2014). What causes the favourite-longshot bias? Further evidence from tennis. *Applied Economics Letters*, *21*(2), 90–92.

Le, N. A. (2026). *Decomposing crowd wisdom: Domain-specific calibration dynamics in prediction markets* [Preprint]. arXiv. https://arxiv.org/abs/2602.19520

Manski, C. F. (2006). Interpreting the predictions of prediction markets. *Economics Letters*, *91*(3), 425–429.

McHale, I., & Morton, A. (2011). A Bradley-Terry type model for forecasting tennis match results. *International Journal of Forecasting*, *27*(2), 619–630.

Moshrefi, N. (2026). *Prices, probabilities, and parlays: Systematic bias in sports prediction markets* [Preprint]. arXiv. https://arxiv.org/abs/2607.14430

Platt, J. C. (1999). Probabilistic outputs for support vector machines and comparisons to regularized likelihood methods. In A. J. Smola, P. Bartlett, B. Schölkopf, & D. Schuurmans (Eds.), *Advances in large margin classifiers* (pp. 61–74). MIT Press.

Ramirez, P., Reade, J. J., & Singleton, C. (2023). Betting on a buzz: Mispricing and inefficiency in online sportsbooks. *International Journal of Forecasting*, *39*(3), 1413–1423.

Reichenbach, F., & Walther, M. (2025). *Exploring decentralized prediction markets: Accuracy, skill, and bias on Polymarket* (SSRN Working Paper No. 5910522). https://ssrn.com/abstract=5910522

Shin, H. S. (1993). Measuring the incidence of insider trading in a market for state-contingent claims. *The Economic Journal*, *103*(420), 1141–1153.

Sirolly, A., Ma, H., Kanoria, Y., & Sethi, R. (2025). *Network-based detection of wash trading* (SSRN Working Paper No. 5714122). https://ssrn.com/abstract=5714122

Spann, M., & Skiera, B. (2009). Sports forecasting: A comparison of the forecast accuracy of prediction markets, betting odds and tipsters. *Journal of Forecasting*, *28*(1), 55–72.

Štrumbelj, E. (2014). On determining probability forecasts from betting odds. *International Journal of Forecasting*, *30*(4), 934–943.

Walsh, C., & Joshi, A. (2024). Machine learning for sports betting: Should model selection be based on accuracy or calibration? *Machine Learning with Applications*, *16*, Article 100539.

Wilkens, S. (2021). Sports prediction and betting models in the machine learning age: The case of tennis. *Journal of Sports Analytics*, *7*, 99–117.

Wolfers, J., & Zitzewitz, E. (2004). Prediction markets. *Journal of Economic Perspectives*, *18*(2), 107–126.

Wunderlich, F., & Memmert, D. (2020). Are betting returns a useful measure of accuracy in (sports) forecasting? *International Journal of Forecasting*, *36*(2), 713–722.

# S9. Additional tables and figures

**Table S1. Outcome encompassing, all strata (V2 and V3).** M0: logit of the tracked side’s outcome on the logit of the mid at horizon $h$; M1 adds the logit of the model’s first-scan probability. Standard errors in parentheses are model-based (MLE) and clustered on tournament (CR1). $p$ cl. is from $t$ with $G - 1$ degrees of freedom; $p$ LR is the likelihood-ratio test of M1 against M0. ΔLL and ΔAUC compare M1 with M0 out of sample under leave-one-tournament-out refitting, with 95% tournament-bootstrap intervals; negative ΔLL and positive ΔAUC favour adding the model. Tight: spread below 0.05 at the tick of the mid; wide: otherwise; all: both. † marks cells with fewer than 100 markets or fewer than 20 tournaments.

| Model | Horizon | Book | n | G | Median spread | $b_{mkt}$ (SE MLE / SE cl.) | $b_{mod}$ (SE MLE / SE cl.) | $p$ MLE | $p$ cl. | $p$ LR | ΔLL [95% CI] | ΔAUC [95% CI] |
|---|---|---|---|---|---|---|---|---|---|---|---|---|
| V2 | First scan | tight | 450 | 46 | 0.010 | +0.738 (0.142 / 0.121) | +0.102 (0.102 / 0.067) | 0.314 | 0.131 | 0.314 | −0.0002 [−0.0030, +0.0042] | +0.0003 [−0.0053, +0.0063] |
| V2 | First scan | wide | 1471 | 51 | 0.780 | +0.305 (0.106 / 0.110) | +0.338 (0.044 / 0.046) | 2.05e-14 | 1.67e-09 | 4.72e-15 | −0.0202 [−0.0315, −0.0093] | +0.1177 [+0.0805, +0.1545] |
| V2 | First scan | all | 1921 | 51 | 0.550 | +0.438 (0.078 / 0.082) | +0.306 (0.040 / 0.041) | 2.64e-14 | 1.46e-09 | 9.16e-15 | −0.0151 [−0.0234, −0.0074] | +0.0726 [+0.0428, +0.1068] |
| V2 | T-24h | tight | 596 | 36 | 0.010 | +0.767 (0.121 / 0.098) | +0.000 (0.086 / 0.067) | 0.996 | 0.995 | 0.996 | +0.0013 [+0.0004, +0.0025] | −0.0020 [−0.0035, −0.0008] |
| V2 | T-24h | wide | 417 | 45 | 0.440 | +0.545 (0.186 / 0.160) | +0.206 (0.089 / 0.085) | 0.021 | 0.020 | 0.020 | −0.0042 [−0.0151, +0.0062] | +0.0429 [+0.0086, +0.0839] |
| V2 | T-24h | all | 1013 | 47 | 0.020 | +0.666 (0.096 / 0.080) | +0.100 (0.061 / 0.058) | 0.103 | 0.093 | 0.103 | −0.0004 [−0.0035, +0.0027] | +0.0045 [−0.0045, +0.0210] |
| V2 | T-12h | tight | 1632 | 49 | 0.010 | +1.044 (0.082 / 0.074) | −0.102 (0.053 / 0.048) | 0.056 | 0.039 | 0.055 | −0.0006 [−0.0031, +0.0014] | +0.0012 [−0.0018, +0.0045] |
| V2 | T-12h | wide | 154 | 37 | 0.290 | +1.022 (0.385 / 0.283) | +0.522 (0.164 / 0.185) | 0.001 | 0.008 | 8.63e-04 | −0.0256 [−0.0644, +0.0289] | +0.0965 [−0.0007, +0.1724] |
| V2 | T-12h | all | 1786 | 51 | 0.010 | +1.001 (0.078 / 0.075) | −0.035 (0.050 / 0.051) | 0.486 | 0.495 | 0.486 | +0.0005 [−0.0004, +0.0016] | −0.0008 [−0.0038, +0.0007] |
| V2 | T-6h | tight | 1838 | 49 | 0.010 | +1.047 (0.075 / 0.068) | −0.080 (0.050 / 0.046) | 0.111 | 0.084 | 0.111 | −0.0002 [−0.0020, +0.0013] | +0.0009 [−0.0015, +0.0033] |
| V2 | T-6h | wide † | 54 | 10 | 0.860 | +1.274 (1.114 / 0.889) | +0.948 (0.338 / 0.241) | 0.005 | 0.003 | 0.001 | −0.0709 [−0.1746, +0.1546] | +0.2241 [+0.0000, +0.3475] |

| Model | Horizon | Book | n | G | Median spread | $b_{mkt}$ (SE MLE / SE cl.) | $b_{mod}$ (SE MLE / SE cl.) | $p$ MLE | $p$ cl. | $p$ LR | ΔLL [95% CI] | ΔAUC [95% CI] |
|---|---|---|---|---|---|---|---|---|---|---|---|---|
| V2 | T-6h | all | 1892 | 51 | 0.010 | +1.024 (0.074 / 0.069) | −0.045 (0.049 / 0.049) | 0.360 | 0.366 | 0.359 | +0.0003 [−0.0007, +0.0017] | −0.0002 [−0.0030, +0.0016] |
| V2 | T-2h | tight | 1857 | 49 | 0.010 | +1.040 (0.074 / 0.064) | −0.070 (0.050 / 0.042) | 0.165 | 0.101 | 0.164 | −0.0001 [−0.0015, +0.0011] | +0.0005 [−0.0014, +0.0025] |
| V2 | T-2h | wide † | 52 | 11 | 0.925 | +1.398 (1.174 / 1.115) | +0.620 (0.310 / 0.391) | 0.046 | 0.144 | 0.033 | +0.1314 [−0.0025, +0.2937] | −0.1473 [−0.2157, +0.0505] |
| V2 | T-2h | all | 1909 | 51 | 0.010 | +1.026 (0.074 / 0.065) | −0.046 (0.049 / 0.047) | 0.351 | 0.336 | 0.351 | +0.0003 [−0.0008, +0.0015] | −0.0004 [−0.0029, +0.0013] |
| V2 | T0 | tight | 1836 | 49 | 0.010 | +1.020 (0.073 / 0.061) | −0.073 (0.050 / 0.043) | 0.148 | 0.100 | 0.147 | −0.0002 [−0.0017, +0.0012] | +0.0004 [−0.0018, +0.0027] |
| V2 | T0 | wide † | 85 | 21 | 0.330 | +0.779 (0.398 / 0.497) | +0.539 (0.237 / 0.361) | 0.023 | 0.151 | 0.017 | +0.0285 [−0.0137, +0.1239] | −0.0686 [−0.1506, +0.0269] |
| V2 | T0 | all | 1921 | 51 | 0.010 | +1.001 (0.072 / 0.065) | −0.043 (0.049 / 0.049) | 0.375 | 0.381 | 0.375 | +0.0003 [−0.0008, +0.0017] | −0.0005 [−0.0036, +0.0013] |
| V3 | First scan | tight | 452 | 46 | 0.010 | +0.879 (0.139 / 0.137) | −0.056 (0.108 / 0.094) | 0.607 | 0.558 | 0.606 | +0.0015 [−0.0003, +0.0034] | −0.0027 [−0.0090, +0.0008] |
| V3 | First scan | wide | 1473 | 51 | 0.780 | +0.365 (0.104 / 0.096) | +0.358 (0.048 / 0.043) | 8.74e-14 | 6.77e-11 | 2.09e-14 | −0.0194 [−0.0285, −0.0102] | +0.1178 [+0.0884, +0.1476] |
| V3 | First scan | all | 1925 | 51 | 0.550 | +0.496 (0.076 / 0.073) | +0.299 (0.043 / 0.037) | 4.06e-12 | 1.38e-10 | 1.86e-12 | −0.0126 [−0.0184, −0.0063] | +0.0659 [+0.0440, +0.0942] |
| V3 | T-24h | tight | 597 | 36 | 0.010 | +0.771 (0.115 / 0.088) | +0.006 (0.093 / 0.067) | 0.946 | 0.926 | 0.946 | +0.0010 [+0.0005, +0.0017] | −0.0015 [−0.0026, −0.0003] |
| V3 | T-24h | wide | 415 | 45 | 0.440 | +0.490 (0.187 / 0.182) | +0.290 (0.094 / 0.087) | 0.002 | 0.002 | 0.002 | −0.0096 [−0.0235, +0.0047] | +0.0644 [+0.0136, +0.1197] |
| V3 | T-24h | all | 1012 | 47 | 0.020 | +0.648 (0.093 / 0.083) | +0.150 (0.065 / 0.061) | 0.022 | 0.017 | 0.022 | −0.0017 [−0.0068, +0.0020] | +0.0107 [+0.0003, +0.0345] |
| V3 | T-12h | tight | 1632 | 49 | 0.010 | +1.035 (0.078 / 0.070) | −0.103 (0.057 / 0.050) | 0.070 | 0.047 | 0.069 | −0.0005 [−0.0022, +0.0013] | −0.0003 [−0.0034, +0.0024] |

| Model | Horizon | Book | n | G | Median spread | $b_{mkt}$ (SE MLE / SE cl.) | $b_{mod}$ (SE MLE / SE cl.) | $p$ MLE | $p$ cl. | $p$ LR | ΔLL [95% CI] | ΔAUC [95% CI] |
|---|---|---|---|---|---|---|---|---|---|---|---|---|
| V3 | T-12h | wide | 158 | 37 | 0.310 | +0.937 (0.372 / 0.263) | +0.566 (0.192 / 0.200) | 0.003 | 0.008 | 0.002 | −0.0211 [−0.0544, +0.0283] | +0.0846 [+0.0040, +0.1468] |
| V3 | T-12h | all | 1790 | 51 | 0.010 | +1.004 (0.076 / 0.069) | −0.042 (0.054 / 0.052) | 0.434 | 0.425 | 0.434 | +0.0004 [−0.0004, +0.0014] | −0.0009 [−0.0033, +0.0003] |
| V3 | T-6h | tight | 1840 | 49 | 0.010 | +1.052 (0.073 / 0.072) | −0.096 (0.054 / 0.050) | 0.074 | 0.063 | 0.074 | −0.0004 [−0.0020, +0.0012] | −0.0001 [−0.0028, +0.0025] |
| V3 | T-6h | wide† | 56 | 10 | 0.860 | +1.049 (0.863 / 0.619) | +1.000 (0.370 / 0.181) | 0.007 | 3.72e-04 | 0.002 | −0.0549 [−0.1786, +0.0662] | +0.1445 [−0.0375, +0.2572] |
| V3 | T-6h | all | 1896 | 51 | 0.010 | +1.032 (0.072 / 0.073) | −0.060 (0.052 / 0.056) | 0.249 | 0.283 | 0.248 | +0.0002 [−0.0010, +0.0017] | −0.0007 [−0.0037, +0.0013] |
| V3 | T-2h | tight | 1859 | 49 | 0.010 | +1.047 (0.072 / 0.070) | −0.086 (0.053 / 0.051) | 0.107 | 0.099 | 0.107 | −0.0002 [−0.0017, +0.0014] | −0.0001 [−0.0028, +0.0022] |
| V3 | T-2h | wide† | 54 | 11 | 0.930 | +2.295 (1.343 / 1.787) | +0.840 (0.347 / 0.172) | 0.015 | 6.31e-04 | 0.008 | −0.0349 [−0.0818, +0.2231] | +0.0868 [−0.3000, +0.1868] |
| V3 | T-2h | all | 1913 | 51 | 0.010 | +1.035 (0.071 / 0.070) | −0.060 (0.052 / 0.055) | 0.250 | 0.276 | 0.249 | +0.0002 [−0.0010, +0.0016] | −0.0006 [−0.0035, +0.0013] |
| V3 | T0 | tight | 1838 | 49 | 0.010 | +1.023 (0.071 / 0.065) | −0.082 (0.053 / 0.049) | 0.126 | 0.102 | 0.125 | −0.0002 [−0.0016, +0.0013] | −0.0003 [−0.0025, +0.0018] |
| V3 | T0 | wide† | 87 | 21 | 0.470 | +1.004 (0.394 / 0.486) | +0.592 (0.261 / 0.317) | 0.023 | 0.076 | 0.017 | +0.0085 [−0.0445, +0.1215] | −0.0030 [−0.1865, +0.1220] |
| V3 | T0 | all | 1925 | 51 | 0.010 | +1.007 (0.069 / 0.069) | −0.053 (0.052 / 0.056) | 0.310 | 0.351 | 0.310 | +0.0003 [−0.0008, +0.0017] | −0.0009 [−0.0041, +0.0009] |

**Table S2. Outcome encompassing for the rebuild (V4).** As Table S1, with V4’s offline probability in place of the live first-scan probability, on the loose (486 markets) and strict (345) joins of Section S1. V4’s probabilities carry no timestamp, so at T-24h their availability is assumed (§5.3).

| Join | Horizon | Book | n | G | Median spread | $b_{mkt}$ (SE MLE / SE cl.) | $b_{mod}$ (SE MLE / SE cl.) | $p$ MLE | $p$ cl. | $p$ LR | ΔLL [95% CI] | ΔAUC [95% CI] |
|---|---|---|---|---|---|---|---|---|---|---|---|---|
| loose | T-24h | tight† | 103 | 15 | 0.010 | +0.010 (0.307 / 0.241) | +0.834 (0.431 / 0.277) | 0.053 | 0.009 | 0.046 | −0.0136 [−0.0426, +0.0190] | +0.0400 [−0.0315, +0.1043] |
| loose | T-24h | wide† | 80 | 18 | 0.400 | +0.723 (0.519 / | +0.798 (0.469 / | 0.089 | 0.172 | 0.078 | −0.0018 [−0.0589, | +0.0673 [−0.0371, |

| Join | Horizon | Book | n | G | Median spread | $b_{mkt}$ (SE MLE / SE cl.) | $b_{mod}$ (SE MLE / SE cl.) | $p$ MLE | $p$ cl. | $p$ LR | ΔLL [95% CI] | ΔAUC [95% CI] |
|---|---|---|---|---|---|---|---|---|---|---|---|---|
| | | | | | | 0.460) | 0.560) | | | | +0.0435] | +0.1491] |
| loose | T-24h | all† | 183 | 19 | 0.030 | +0.173 (0.253 / 0.205) | +0.810 (0.315 / 0.250) | 0.010 | 0.004 | 0.008 | −0.0148 [−0.0428, +0.0091] | +0.0453 [−0.0030, +0.0975] |
| loose | T-6h | tight | 481 | 25 | 0.010 | +0.992 (0.176 / 0.125) | +0.027 (0.202 / 0.180) | 0.893 | 0.882 | 0.893 | +0.0018 [+0.0009, +0.0027] | −0.0018 [−0.0035, +0.0002] |
| loose | T-6h | wide | 2 | — | — | not estimated (n < 30) | | | | | | |
| loose | T-6h | all | 483 | 25 | 0.010 | +0.989 (0.176 / 0.124) | +0.035 (0.202 / 0.181) | 0.863 | 0.849 | 0.863 | +0.0018 [+0.0009, +0.0028] | −0.0018 [−0.0037, +0.0003] |
| loose | T0 | tight | 482 | 25 | 0.010 | +0.996 (0.168 / 0.135) | +0.026 (0.199 / 0.191) | 0.898 | 0.895 | 0.898 | +0.0021 [+0.0011, +0.0030] | −0.0014 [−0.0029, −0.0002] |
| loose | T0 | wide | 4 | — | — | not estimated (n < 30) | | | | | | |
| loose | T0 | all | 486 | 25 | 0.010 | +1.006 (0.168 / 0.137) | +0.025 (0.199 / 0.193) | 0.901 | 0.899 | 0.901 | +0.0021 [+0.0012, +0.0030] | −0.0015 [−0.0029, −0.0003] |
| strict | T-24h | tight† | 58 | 13 | 0.020 | +0.175 (0.346 / 0.250) | +0.999 (0.623 / 0.453) | 0.109 | 0.048 | 0.091 | −0.0175 [−0.0697, +0.0233] | +0.0514 [−0.0623, +0.1449] |
| strict | T-24h | wide† | 71 | 16 | 0.370 | +0.700 (0.517 / 0.469) | +0.649 (0.485 / 0.584) | 0.181 | 0.284 | 0.172 | +0.0091 [−0.0435, +0.0508] | +0.0473 [−0.0616, +0.1618] |
| strict | T-24h | all† | 129 | 18 | 0.060 | +0.353 (0.280 / 0.198) | +0.804 (0.382 / 0.359) | 0.035 | 0.039 | 0.030 | −0.0112 [−0.0532, +0.0160] | +0.0363 [−0.0164, +0.1136] |
| strict | T-6h | tight | 340 | 24 | 0.010 | +0.956 (0.193 / 0.107) | +0.122 (0.249 / 0.217) | 0.624 | 0.579 | 0.624 | +0.0021 [−0.0006, +0.0049] | −0.0035 [−0.0082, +0.0010] |
| strict | T-6h | wide | 2 | — | — | not estimated (n < 30) | | | | | | |
| strict | T-6h | all | 342 | 24 | 0.010 | +0.952 (0.192 / 0.107) | +0.134 (0.249 / 0.219) | 0.590 | 0.546 | 0.589 | +0.0021 [−0.0009, +0.0051] | −0.0036 [−0.0089, +0.0011] |
| strict | T0 | tight | 341 | 24 | 0.010 | +0.956 (0.183 / 0.125) | +0.135 (0.246 / 0.231) | 0.583 | 0.564 | 0.583 | +0.0024 [−0.0010, +0.0054] | −0.0023 [−0.0062, +0.0030] |
| strict | T0 | wide | 4 | — | — | not estimated (n < 30) | | | | | | |
| strict | T0 | all | 345 | 24 | 0.010 | +0.968 (0.183 / 0.127) | +0.137 (0.246 / 0.233) | 0.577 | 0.561 | 0.577 | +0.0024 [−0.0010, +0.0055] | −0.0020 [−0.0061, +0.0029] |

**Table S3. The rating control in the outcome test.** The test of Table S1 with the honest first-scan Elo probability in place of the model’s, on the markets where it is recorded, with the model refitted on the same markets for comparison. $p$ cl. refers to the Elo coefficient.

| Sample | Horizon | Book | n | $b_{elo}$ | $p$ cl. | Elo: ΔLL [CI] | Elo: ΔAUC [CI] | Model, same markets: $b_{mod}$ | Model: ΔLL [CI] | Model: ΔAUC [CI] |
|---|---|---|---|---|---|---|---|---|---|---|
| V2 | First scan | tight | 379 | −0.068 | 0.727 | +0.0017 [−0.0003, +0.0050] | −0.0014 [−0.0058, +0.0013] | +0.093 | +0.0004 [−0.0024, +0.0047] | −0.0010 [−0.0072, +0.0054] |

| Sample | Horizon | Book | n | $b_{elo}$ | $p$ cl. | Elo: ΔLL [CI] | Elo: ΔAUC [CI] | Model, same markets: $b_{mod}$ | Model: ΔLL [CI] | Model: ΔAUC [CI] |
|---|---|---|---|---|---|---|---|---|---|---|
| V2 | First scan | wide | 1156 | +0.739 | 3.56e-10 | −0.0388 [−0.0561, −0.0222] | +0.1694 [+0.1271, +0.2183] | +0.325 | −0.0183 [−0.0301, −0.0070] | +0.1181 [+0.0782, +0.1624] |
| V2 | First scan | all | 1535 | +0.651 | 3.79e-10 | −0.0264 [−0.0391, −0.0139] | +0.1052 [+0.0672, +0.1570] | +0.292 | −0.0136 [−0.0216, −0.0060] | +0.0712 [+0.0398, +0.1139] |
| V2 | T-24h | tight | 478 | +0.134 | 0.531 | +0.0026 [−0.0020, +0.0067] | −0.0049 [−0.0129, +0.0023] | −0.018 | +0.0006 [+0.0002, +0.0018] | −0.0011 [−0.0050, +0.0002] |
| V2 | T-24h | wide | 338 | +0.811 | 1.01e-04 | −0.0294 [−0.0563, −0.0040] | +0.1368 [+0.0582, +0.2151] | +0.227 | −0.0050 [−0.0174, +0.0078] | +0.0596 [+0.0095, +0.1154] |
| V2 | T-24h | all | 816 | +0.499 | 0.002 | −0.0078 [−0.0234, +0.0038] | +0.0220 [−0.0034, +0.0697] | +0.107 | −0.0006 [−0.0043, +0.0024] | +0.0057 [−0.0061, +0.0274] |
| V2 | T-12h | tight | 1314 | −0.161 | 0.150 | −0.0001 [−0.0022, +0.0022] | +0.0001 [−0.0039, +0.0034] | −0.123 | −0.0010 [−0.0040, +0.0018] | +0.0019 [−0.0023, +0.0058] |
| V2 | T-12h | wide | 129 | +0.973 | 0.006 | −0.0274 [−0.0631, +0.0274] | +0.0970 [−0.0172, +0.1839] | +0.577 | −0.0340 [−0.0816, +0.0367] | +0.1177 [−0.0125, +0.2181] |
| V2 | T-12h | all | 1443 | −0.018 | 0.888 | +0.0010 [+0.0003, +0.0020] | −0.0019 [−0.0051, −0.0005] | −0.041 | +0.0006 [−0.0007, +0.0022] | −0.0012 [−0.0051, +0.0011] |
| V2 | T-6h | tight | 1471 | −0.152 | 0.162 | −0.0000 [−0.0019, +0.0020] | −0.0002 [−0.0034, +0.0025] | −0.089 | −0.0002 [−0.0022, +0.0020] | +0.0008 [−0.0025, +0.0038] |
| V2 | T-6h | wide† | 50 | +1.306 | 0.128 | +0.1885 [−0.0065, +0.3588] | −0.1908 [−0.2529, +0.0208] | +0.873 | −0.0294 [−0.0952, +0.1704] | +0.1779 [−0.0714, +0.2893] |
| V2 | T-6h | all | 1521 | −0.086 | 0.482 | +0.0007 [−0.0007, +0.0026] | −0.0013 [−0.0053, +0.0009] | −0.052 | +0.0005 [−0.0011, +0.0023] | −0.0006 [−0.0045, +0.0017] |
| V2 | T-2h | tight | 1475 | −0.144 | 0.142 | −0.0001 [−0.0017, +0.0016] | −0.0001 [−0.0031, +0.0024] | −0.079 | −0.0001 [−0.0018, +0.0015] | +0.0004 [−0.0023, +0.0028] |
| V2 | T-2h | wide† | 48 | +1.083 | 0.187 | +2.8645 [+0.0713, +3.6361] | −0.2661 [−0.3510, −0.0556] | +0.606 | +0.1404 [+0.0380, +0.4033] | −0.1809 [−0.2446, +0.1807] |
| V2 | T-2h | all | 1523 | −0.086 | 0.458 | +0.0006 [−0.0007, +0.0024] | −0.0011 [−0.0053, +0.0010] | −0.051 | +0.0004 [−0.0010, +0.0021] | −0.0009 [−0.0047, +0.0014] |
| V2 | T0 | tight | 1462 | −0.151 | 0.133 | −0.0001 [−0.0019, +0.0018] | +0.0001 [−0.0032, +0.0026] | −0.080 | −0.0001 [−0.0018, +0.0018] | +0.0005 [−0.0029, +0.0033] |
| V2 | T0 | wide† | 73 | +0.771 | 0.386 | +0.1466 [+0.0212, +0.2577] | −0.1814 [−0.2748, −0.0017] | +0.527 | +0.0492 [−0.0042, +0.1583] | −0.1022 [−0.2098, +0.0434] |
| V2 | T0 | all | 1535 | −0.083 | 0.507 | +0.0008 [−0.0008, +0.0029] | −0.0012 [−0.0058, +0.0012] | −0.044 | +0.0006 [−0.0007, +0.0023] | −0.0010 [−0.0052, +0.0014] |
| V3 | First scan | tight | 381 | −0.081 | 0.674 | +0.0016 [−0.0006, +0.0051] | −0.0015 [−0.0060, +0.0013] | −0.128 | +0.0011 [−0.0038, +0.0057] | −0.0015 [−0.0105, +0.0078] |
| V3 | First scan | wide | 1159 | +0.742 | 4.89e-10 | −0.0389 [−0.0566, −0.0220] | +0.1714 [+0.1294, +0.2214] | +0.378 | −0.0214 [−0.0311, −0.0107] | +0.1325 [+0.0963, +0.1718] |
| V3 | First scan | all | 1540 | +0.653 | 4.54e-10 | −0.0265 [−0.0392, −0.0137] | +0.1060 [+0.0674, +0.1575] | +0.300 | −0.0125 [−0.0199, −0.0053] | +0.0718 [+0.0451, +0.1094] |
| V3 | T-24h | tight | 480 | +0.123 | 0.558 | +0.0025 [−0.0016, | −0.0045 [−0.0122, | +0.044 | +0.0012 [−0.0003, | −0.0014 [−0.0033, |

| Sample | Horizon | Book | n | $b_{elo}$ | $p$ cl. | Elo: ΔLL [CI] | Elo: ΔAUC [CI] | Model, same markets: $b_{mod}$ | Model: ΔLL [CI] | Model: ΔAUC [CI] |
|---|---|---|---|---|---|---|---|---|---|---|
| | | | | | | +0.0064] | +0.0019] | | +0.0026] | +0.0018] |
| V3 | T-24h | wide | 336 | +0.790 | 1.71e-04 | −0.0266 [−0.0519, −0.0024] | +0.1346 [+0.0569, +0.2146] | +0.337 | −0.0126 [−0.0331, +0.0084] | +0.0913 [+0.0076, +0.1683] |
| V3 | T-24h | all | 816 | +0.478 | 0.003 | −0.0069 [−0.0219, +0.0038] | +0.0206 [−0.0031, +0.0671] | +0.201 | −0.0034 [−0.0107, +0.0029] | +0.0177 [+0.0019, +0.0521] |
| V3 | T-12h | tight | 1315 | −0.202 | 0.060 | −0.0006 [−0.0030, +0.0021] | +0.0007 [−0.0035, +0.0045] | −0.082 | +0.0000 [−0.0017, +0.0016] | −0.0006 [−0.0033, +0.0018] |
| V3 | T-12h | wide | 133 | +1.035 | 0.003 | −0.0339 [−0.0721, +0.0185] | +0.0978 [−0.0124, +0.1857] | +0.596 | −0.0226 [−0.0598, +0.0373] | +0.0928 [−0.0166, +0.1784] |
| V3 | T-12h | all | 1448 | −0.031 | 0.810 | +0.0010 [+0.0001, +0.0022] | −0.0019 [−0.0054, −0.0002] | −0.019 | +0.0007 [+0.0002, +0.0014] | −0.0012 [−0.0034, −0.0002] |
| V3 | T-6h | tight | 1474 | −0.189 | 0.074 | −0.0005 [−0.0026, +0.0020] | +0.0001 [−0.0035, +0.0033] | −0.093 | −0.0002 [−0.0020, +0.0016] | −0.0003 [−0.0034, +0.0022] |
| V3 | T-6h | wide† | 52 | +1.411 | 0.136 | +0.2024 [+0.0031, +0.4483] | −0.2069 [−0.2589, +0.0000] | +1.069 | −0.0344 [−0.2008, +0.0422] | +0.1514 [+0.0000, +0.2422] |
| V3 | T-6h | all | 1526 | −0.115 | 0.357 | +0.0005 [−0.0013, +0.0030] | −0.0011 [−0.0062, +0.0018] | −0.055 | +0.0004 [−0.0008, +0.0019] | −0.0010 [−0.0044, +0.0010] |
| V3 | T-2h | tight | 1478 | −0.181 | 0.055 | −0.0005 [−0.0023, +0.0015] | +0.0003 [−0.0030, +0.0031] | −0.091 | −0.0002 [−0.0019, +0.0015] | −0.0000 [−0.0028, +0.0024] |
| V3 | T-2h | wide† | 50 | +1.093 | 0.205 | +2.7285 [+0.0773, +3.4209] | −0.2343 [−0.5000, −0.0694] | +0.822 | −0.0072 [−0.0659, +0.4597] | +0.0845 [−0.7089, +0.1994] |
| V3 | T-2h | all | 1528 | −0.120 | 0.300 | +0.0003 [−0.0013, +0.0026] | −0.0008 [−0.0056, +0.0019] | −0.058 | +0.0004 [−0.0008, +0.0020] | −0.0008 [−0.0042, +0.0012] |
| V3 | T0 | tight | 1465 | −0.188 | 0.051 | −0.0005 [−0.0026, +0.0015] | +0.0006 [−0.0030, +0.0038] | −0.086 | −0.0001 [−0.0017, +0.0015] | −0.0000 [−0.0026, +0.0022] |
| V3 | T0 | wide† | 75 | +0.779 | 0.392 | +0.1431 [+0.0221, +0.2549] | −0.1847 [−0.2759, −0.0017] | +0.635 | +0.0116 [−0.0595, +0.1788] | +0.0291 [−0.2937, +0.1679] |
| V3 | T0 | all | 1540 | −0.115 | 0.356 | +0.0005 [−0.0014, +0.0033] | −0.0009 [−0.0064, +0.0020] | −0.045 | +0.0006 [−0.0005, +0.0021] | −0.0013 [−0.0051, +0.0007] |

**Table S4. Logistic slope of the outcome on the mid, by horizon.** Population of Table S13. M0 slope $b_{mkt}$ with model-based and tournament-clustered standard errors; $p$ values test $b_{mkt} = 1$. A slope below one corresponds to prices too spread, as does a positive Spiegelhalter $Z$.

| Horizon | Book | n | G | Median spread | $b_{mkt}$ (SE MLE / SE cl.) | $p(b = 1)$ MLE | $p(b = 1)$ cl. | Spiegelhalter $Z$ ($p$) |
|---|---|---|---|---|---|---|---|---|
| T-30h | all | 1425 | 109 | 0.140 | +0.799 (0.080 / 0.063) | 0.012 | 0.002 | +2.41 (0.016) |
| T-30h | tight | 594 | 58 | 0.010 | +0.816 (0.095 / 0.064) | 0.054 | 0.006 | +1.80 (0.072) |
| T-30h | wide | 831 | 100 | 0.710 | +0.756 (0.148 / 0.147) | 0.099 | 0.101 | +1.64 (0.101) |
| T-24h | all | 1611 | 130 | 0.040 | +0.793 (0.069 / 0.053) | 0.003 | 1.41e-04 | +3.00 (0.003) |
| T-24h | tight | 810 | 89 | 0.010 | +0.803 (0.078 / 0.059) | 0.011 | 0.001 | +2.48 (0.013) |
| T-24h | wide | 801 | 108 | 0.660 | +0.750 (0.148 / 0.136) | 0.090 | 0.068 | +1.71 (0.088) |
| T-12h | all | 3562 | 185 | 0.020 | +0.945 (0.048 / 0.046) | 0.245 | 0.233 | +1.17 (0.243) |

| Horizon | Book | n | G | Median spread | $b_{mkt}$ (SE MLE / SE cl.) | $p(b = 1)$ MLE | $p(b = 1)$ cl. | Spiegelhalter $Z$ ($p$) |
|---|---|---|---|---|---|---|---|---|
| T-12h | tight | 2477 | 155 | 0.010 | +0.952 (0.051 / 0.049) | 0.347 | 0.331 | +0.85 (0.396) |
| T-12h | wide | 1085 | 155 | 0.800 | +0.892 (0.135 / 0.137) | 0.423 | 0.433 | +1.06 (0.289) |
| T-6h | all | 4942 | 193 | 0.010 | +0.996 (0.037 / 0.038) | 0.904 | 0.907 | +0.17 (0.863) |
| T-6h | tight | 3949 | 169 | 0.010 | +0.968 (0.039 / 0.038) | 0.401 | 0.393 | +0.79 (0.427) |
| T-6h | wide | 993 | 118 | 0.690 | +1.244 (0.124 / 0.112) | 0.049 | 0.031 | −1.70 (0.088) |
| T-2h | all | 5344 | 194 | 0.010 | +1.008 (0.035 / 0.034) | 0.814 | 0.807 | −0.10 (0.919) |
| T-2h | tight | 4485 | 172 | 0.010 | +0.998 (0.036 / 0.036) | 0.963 | 0.963 | +0.09 (0.926) |
| T-2h | wide | 859 | 112 | 0.630 | +1.121 (0.125 / 0.109) | 0.334 | 0.270 | −0.64 (0.521) |
| T-30m | all | 5442 | 194 | 0.010 | +1.004 (0.034 / 0.033) | 0.897 | 0.894 | −0.02 (0.987) |
| T-30m | tight | 4528 | 176 | 0.010 | +1.010 (0.036 / 0.034) | 0.787 | 0.776 | −0.26 (0.797) |
| T-30m | wide | 914 | 116 | 0.490 | +0.957 (0.107 / 0.110) | 0.691 | 0.700 | +0.71 (0.475) |
| T0 | all | 5498 | 194 | 0.020 | +1.013 (0.034 / 0.034) | 0.709 | 0.707 | −0.27 (0.791) |
| T0 | tight | 3926 | 172 | 0.010 | +1.006 (0.038 / 0.037) | 0.881 | 0.878 | −0.16 (0.875) |
| T0 | wide | 1572 | 149 | 0.120 | +1.038 (0.074 / 0.073) | 0.609 | 0.608 | −0.27 (0.790) |

**Table S5. Robustness of the day-out slope.** Checks r1–r6 of the follow-up batch, whose reporting rules were fixed before it was run (§5.3). $n$ in parentheses is the change from the baseline.

| Horizon | Book | Check | Variant | n (change) | G | $b_{mkt}$ (SE MLE / SE cl.) | $p(b = 1)$ cl. | $p(b = 1)$ MLE | Spiegelhalter $Z$ ($p$) |
|---|---|---|---|---|---|---|---|---|---|
| T-24h | tight | — | baseline | 810 (0) | 89 | +0.803 (0.078 / 0.059) | 0.001 | 0.011 | +2.48 (0.013) |
| T-24h | tight | r1 | without the 0.10–0.20 bin | 754 (−56) | 87 | +0.873 (0.088 / 0.065) | 0.053 | 0.151 | +1.54 (0.124) |
| T-24h | tight | r2 | first half (to 25 May) | 492 (−318) | 42 | +0.875 (0.109 / 0.089) | 0.168 | 0.248 | +1.10 (0.269) |
| T-24h | tight | r2 | second half (after 25 May) | 318 (−492) | 49 | +0.721 (0.111 / 0.088) | 0.003 | 0.012 | +2.51 (0.012) |
| T-24h | tight | r3 | without the feed gap (19–31 May) | 392 (−418) | 65 | +0.751 (0.114 / 0.083) | 0.004 | 0.030 | +2.37 (0.018) |
| T-24h | tight | r4 | without resolution within 0.75 h of start | 800 (−10) | 89 | +0.800 (0.078 / 0.060) | 0.001 | 0.010 | +2.49 (0.013) |
| T-24h | tight | r5 | quote age ≤ 0.08 h (median) | 501 (−309) | 69 | +0.858 (0.107 / 0.093) | 0.131 | 0.185 | +1.50 (0.135) |
| T-24h | tight | r5 | quote age > 0.08 h | 309 (−501) | 40 | +0.749 (0.114 / 0.076) | 0.002 | 0.027 | +2.07 (0.038) |
| T-24h | tight | r6 | spread of exactly 0.05 counted as tight | 836 (+26) | 89 | +0.813 (0.077 / 0.060) | 0.003 | 0.015 | +2.38 (0.017) |
| T-24h | all | — | baseline | 1611 (0) | 130 | +0.793 (0.069 / 0.053) | 1.41e-04 | 0.003 | +3.00 (0.003) |
| T-24h | all | r1 | without the 0.10–0.20 bin | 1545 (−66) | 129 | +0.853 (0.077 / 0.058) | 0.013 | 0.055 | +1.98 (0.047) |
| T-24h | all | r2 | first half (to 25 May) | 857 (−754) | 63 | +0.889 (0.095 / 0.069) | 0.115 | 0.243 | +1.21 (0.225) |
| T-24h | all | r2 | second half (after 25 May) | 754 (−857) | 78 | +0.683 (0.100 / 0.084) | 3.38e-04 | 0.002 | +3.23 (0.001) |
| T-24h | all | r3 | without the feed gap (19–31 May) | 946 (−665) | 95 | +0.786 (0.098 / 0.081) | 0.009 | 0.030 | +2.28 (0.023) |
| T-24h | all | r4 | without resolution within 0.75 h of start | 1597 (−14) | 129 | +0.794 (0.069 / 0.053) | 1.79e-04 | 0.003 | +2.95 (0.003) |
| T-24h | all | r5 | quote age ≤ 0.08 h | 1024 (−587) | 104 | +0.857 (0.092 / 0.076) | 0.065 | 0.121 | +1.74 (0.081) |

| Horizon | Book | Check | Variant | n (change) | G | $b_{mkt}$ (SE MLE / SE cl.) | $p(b = 1)$ cl. | $p(b = 1)$ MLE | Spiegelhalter $Z$ ($p$) |
|---|---|---|---|---|---|---|---|---|---|
| | | | (median) | | | | | | |
| T-24h | all | r5 | quote age > 0.08 h | 587 (−1024) | 69 | +0.720 (0.103 / 0.077) | 5.09e-04 | 0.006 | +2.63 (0.009) |
| T-30h | tight | — | baseline | 594 (0) | 58 | +0.816 (0.095 / 0.064) | 0.006 | 0.054 | +1.80 (0.072) |
| T-30h | tight | r1 | without the 0.10–0.20 bin | 559 (−35) | 58 | +0.831 (0.105 / 0.077) | 0.031 | 0.108 | +1.52 (0.129) |
| T-30h | tight | r2 | first half (to 25 May) | 405 (−189) | 37 | +0.865 (0.119 / 0.097) | 0.174 | 0.257 | +1.11 (0.269) |
| T-30h | tight | r2 | second half (after 25 May) | 189 (−405) | 23 | +0.719 (0.160 / 0.094) | 0.007 | 0.079 | +1.57 (0.116) |
| T-30h | tight | r3 | without the feed gap (19–31 May) | 237 (−357) | 41 | +0.671 (0.159 / 0.100) | 0.002 | 0.038 | +2.29 (0.022) |
| T-30h | tight | r4 | without resolution within 0.75 h of start | 585 (−9) | 56 | +0.811 (0.096 / 0.067) | 0.007 | 0.050 | +1.80 (0.072) |
| T-30h | tight | r5 | quote age ≤ 0.08 h (median) | 371 (−223) | 49 | +0.884 (0.135 / 0.119) | 0.337 | 0.392 | +1.05 (0.292) |
| T-30h | tight | r5 | quote age > 0.08 h | 223 (−371) | 19 | +0.766 (0.136 / 0.077) | 0.007 | 0.085 | +1.52 (0.128) |
| T-30h | tight | r6 | spread of exactly 0.05 counted as tight | 623 (+29) | 60 | +0.795 (0.093 / 0.065) | 0.002 | 0.028 | +2.10 (0.035) |
| T-30h | all | — | baseline | 1425 (0) | 109 | +0.799 (0.080 / 0.063) | 0.002 | 0.012 | +2.41 (0.016) |
| T-30h | all | r1 | without the 0.10–0.20 bin | 1378 (−47) | 109 | +0.794 (0.087 / 0.074) | 0.007 | 0.018 | +2.26 (0.024) |
| T-30h | all | r2 | first half (to 25 May) | 812 (−613) | 61 | +0.893 (0.101 / 0.083) | 0.203 | 0.291 | +1.02 (0.306) |
| T-30h | all | r2 | second half (after 25 May) | 613 (−812) | 58 | +0.620 (0.131 / 0.115) | 0.002 | 0.004 | +2.77 (0.006) |
| T-30h | all | r3 | without the feed gap (19–31 May) | 807 (−618) | 80 | +0.708 (0.120 / 0.099) | 0.004 | 0.015 | +2.48 (0.013) |
| T-30h | all | r4 | without resolution within 0.75 h of start | 1412 (−13) | 108 | +0.791 (0.080 / 0.064) | 0.002 | 0.009 | +2.49 (0.013) |
| T-30h | all | r5 | quote age ≤ 0.08 h (median) | 988 (−437) | 93 | +0.821 (0.104 / 0.094) | 0.060 | 0.086 | +1.84 (0.066) |
| T-30h | all | r5 | quote age > 0.08 h | 437 (−988) | 36 | +0.783 (0.125 / 0.071) | 0.004 | 0.083 | +1.57 (0.116) |

**Table S6. Naive strategies on formed books.** Buy the side whose mid is below 0.5 (long shot) or above it (favourite) at its ask on tight books of the Table S13 population, hold to resolution. Returns in per cent with 95% intervals from bootstraps over markets and over tournaments.

| Horizon | Strategy | n (A / B) | G | Mean entry | Win rate | Gross ROI | CI markets | CI tournaments | Net ROI (fee 0.03) | CI markets | CI tournaments |
|---|---|---|---|---|---|---|---|---|---|---|---|
| T-30h | long shot | 592 (290 / 302) | 58 | 0.324 | 0.336 | +3.76 | [−7.09, +15.52] | [−8.04, +16.33] | +1.88 | [−9.14, +14.05] | [−9.90, +14.46] |
| T-30h | favourite | 592 (302 / 290) | 58 | 0.692 | 0.664 | −4.01 | [−9.53, +1.04] | [−10.39, +1.57] | −4.87 | [−10.41, +0.35] | [−11.30, +0.69] |
| T-24h | long shot | 808 (405 / 403) | 89 | 0.314 | 0.333 | +5.98 | [−4.44, +16.33] | [−3.37, +15.60] | +4.07 | [−6.14, +13.66] | [−5.27, +13.69] |
| T-24h | favourite | 808 (403 / 405) | 89 | 0.702 | 0.667 | −4.95 | [−9.57, −0.30] | [−9.58, −0.82] | −5.78 | [−10.08, −1.19] | [−10.43, −1.64] |
| T-12h | long shot | 2466 (1175 / 1291) | 155 | 0.325 | 0.325 | −0.07 | [−5.71, +5.29] | [−4.76, +5.27] | −1.97 | [−7.64, +3.37] | [−6.65, +3.37] |
| T-12h | favourite | 2466 (1291 / 1175) | 155 | 0.688 | 0.675 | −1.98 | [−4.49, +0.70] | [−4.43, +0.25] | −2.86 | [−5.38, −0.17] | [−5.30, −0.62] |
| T-6h | long shot | 3929 (1890 / 2039) | 168 | 0.314 | 0.313 | −0.19 | [−4.35, +4.07] | [−4.09, +4.02] | −2.10 | [−6.44, +2.33] | [−6.00, +2.10] |
| T-6h | favourite | 3929 (2039 / 1890) | 168 | 0.701 | 0.687 | −1.99 | [−3.89, −0.12] | [−3.90, −0.20] | −2.83 | [−4.80, −0.88] | [−4.73, −1.04] |

| Horizon | Strategy | n (A / B) | G | Mean entry | Win rate | Gross ROI | CI markets | CI tournaments | Net ROI (fee 0.03) | CI markets | CI tournaments |
|---|---|---|---|---|---|---|---|---|---|---|---|
| T-2h | long shot | 4466 (2146 / 2320) | 172 | 0.309 | 0.303 | −1.97 | [−6.05, +2.04] | [−5.67, +1.63] | −3.88 | [−8.19, +0.20] | [−7.58, −0.29] |
| T-2h | favourite | 4466 (2320 / 2146) | 172 | 0.705 | 0.697 | −1.14 | [−2.90, +0.67] | [−2.74, +0.49] | −1.96 | [−3.75, −0.07] | [−3.57, −0.32] |
| T-30m | long shot | 4507 (2148 / 2359) | 175 | 0.307 | 0.299 | −2.61 | [−6.87, +1.41] | [−6.20, +0.77] | −4.53 | [−8.46, −0.00] | [−8.13, −1.16] |
| T-30m | favourite | 4507 (2359 / 2148) | 175 | 0.708 | 0.701 | −0.89 | [−2.63, +0.94] | [−2.39, +0.67] | −1.70 | [−3.67, +0.00] | [−3.19, −0.14] |
| T0 | long shot | 3905 (1847 / 2058) | 170 | 0.304 | 0.297 | −2.59 | [−6.83, +1.78] | [−6.58, +1.60] | −4.51 | [−8.95, −0.05] | [−8.50, −0.33] |
| T0 | favourite | 3905 (2058 / 1847) | 170 | 0.712 | 0.703 | −1.23 | [−3.12, +0.60] | [−2.98, +0.41] | −2.02 | [−3.96, −0.11] | [−3.77, −0.37] |

**Table S7. Trading grid on recalibrated and raw probabilities, later markets.** Each probability is passed through a Platt map refitted daily on matches resolved before the trading day; only markets first scanned after 300 resolved matches had accumulated are traded (from 9 May). Raw: the same markets with the original probabilities. Returns in per cent with 95% bootstrap intervals; the last column is the mean executable edge.

| Version | Horizon | Tercile | n (cal) | Gross ROI, cal [CI] | Net ROI, cal [CI] | n (raw) | Gross ROI, raw [CI] | Net ROI, raw [CI] | Mean edge cal / raw |
|---|---|---|---|---|---|---|---|---|---|
| V2 | T-30h | low | 155 | +6.31 [−10.43, +23.30] | +4.82 [−11.97, +21.02] | 165 | −4.20 [−15.53, +7.32] | −5.06 [−16.11, +6.11] | 0.032 / 0.035 |
| V2 | T-30h | mid | 155 | −7.63 [−25.78, +12.10] | −9.31 [−27.18, +9.39] | 164 | +7.67 [−6.31, +20.46] | +6.49 [−6.54, +20.35] | 0.106 / 0.130 |
| V2 | T-30h | high | 155 | +9.15 [−18.33, +36.08] | +7.11 [−18.46, +34.33] | 164 | −2.17 [−18.11, +13.57] | −3.65 [−19.62, +13.06] | 0.222 / 0.284 |
| V2 | T-24h | low | 187 | +1.59 [−13.85, +18.86] | +0.13 [−15.15, +15.35] | 197 | +1.35 [−8.50, +12.37] | +0.43 [−9.05, +11.27] | 0.031 / 0.038 |
| V2 | T-24h | mid | 186 | +1.52 [−16.82, +18.55] | −0.21 [−18.64, +17.94] | 197 | −6.57 [−18.98, +7.94] | −7.76 [−19.94, +5.57] | 0.105 / 0.129 |
| V2 | T-24h | high | 187 | +8.39 [−14.93, +32.48] | +6.38 [−16.45, +31.90] | 197 | −2.43 [−17.56, +13.00] | −3.89 [−18.46, +10.29] | 0.224 / 0.281 |
| V2 | T-12h | low | 444 | −8.17 [−18.29, +1.46] | −9.65 [−19.55, −0.25] | 453 | +0.67 [−6.74, +7.94] | −0.38 [−7.93, +7.30] | 0.034 / 0.047 |
| V2 | T-12h | mid | 443 | −5.38 [−15.60, +6.39] | −7.10 [−18.84, +4.44] | 452 | −2.97 [−11.17, +5.02] | −4.20 [−12.15, +4.17] | 0.113 / 0.150 |
| V2 | T-12h | high | 443 | −7.86 [−22.58, +7.12] | −9.91 [−24.62, +6.17] | 453 | −12.78 [−23.52, −2.65] | −14.38 [−25.21, −4.84] | 0.233 / 0.302 |
| V2 | T-6h | low | 485 | −1.25 [−10.34, +7.85] | −2.75 [−12.22, +6.69] | 489 | −0.11 [−7.45, +7.40] | −1.18 [−8.73, +6.35] | 0.035 / 0.046 |
| V2 | T-6h | mid | 484 | −11.88 [−22.02, −0.33] | −13.61 [−24.41, −3.36] | 489 | −2.17 [−9.83, +5.57] | −3.38 [−11.61, +4.39] | 0.115 / 0.150 |
| V2 | T-6h | high | 485 | −1.37 [−14.89, +13.20] | −3.43 [−16.31, +11.30] | 489 | −8.65 [−19.12, +1.59] | −10.27 [−19.95, −0.12] | 0.239 / 0.307 |
| V2 | T-2h | low | 485 | +1.49 [−7.92, +10.50] | −0.01 [−9.17, +9.18] | 488 | −3.74 [−10.83, +3.23] | −4.79 [−11.58, +1.77] | 0.036 / 0.048 |
| V2 | T-2h | mid | 484 | −9.22 [−20.38, +1.81] | −10.95 [−21.33, +0.49] | 488 | +1.54 [−6.61, +9.76] | +0.31 [−7.54, +8.84] | 0.117 / 0.152 |
| V2 | T-2h | high | 485 | −1.70 [−16.33, +13.35] | −3.76 [−17.37, +11.07] | 488 | −9.77 [−19.69, −0.09] | −11.40 [−21.52, −0.76] | 0.240 / 0.307 |
| V3 | T-30h | low | 156 | −3.24 [−19.07, +12.19] | −4.71 [−20.72, +10.69] | 160 | +2.50 [−10.60, +15.92] | +1.45 [−11.93, +13.74] | 0.035 / 0.040 |

| Version | Horizon | Tercile | n (cal) | Gross ROI, cal [CI] | Net ROI, cal [CI] | n (raw) | Gross ROI, raw [CI] | Net ROI, raw [CI] | Mean edge cal / raw |
|---|---|---|---|---|---|---|---|---|---|
| V3 | T-30h | mid | 155 | −9.86 [−28.70, +8.25] | −11.61 [−31.72, +6.29] | 159 | +3.04 [−10.66, +15.69] | +1.81 [−11.77, +14.18] | 0.109 / 0.128 |
| V3 | T-30h | high | 155 | +17.71 [−10.72, +49.08] | +15.63 [−12.50, +46.10] | 160 | +0.29 [−18.24, +16.93] | −1.23 [−17.64, +16.38] | 0.229 / 0.268 |
| V3 | T-24h | low | 185 | +14.26 [−1.55, +29.20] | +12.77 [−2.44, +28.86] | 191 | +2.82 [−8.85, +15.53] | +1.81 [−11.33, +14.99] | 0.033 / 0.037 |
| V3 | T-24h | mid | 184 | −1.85 [−19.54, +16.73] | −3.61 [−21.46, +14.51] | 191 | −1.30 [−13.68, +11.39] | −2.51 [−15.07, +10.36] | 0.109 / 0.122 |
| V3 | T-24h | high | 184 | +13.27 [−12.54, +39.55] | +11.20 [−13.75, +35.67] | 191 | +1.62 [−12.43, +18.09] | +0.08 [−15.52, +15.14] | 0.231 / 0.270 |
| V3 | T-12h | low | 447 | −6.25 [−15.50, +2.47] | −7.74 [−17.06, +1.77] | 448 | +7.68 [+0.16, +15.25] | +6.59 [−1.17, +14.59] | 0.036 / 0.043 |
| V3 | T-12h | mid | 446 | −2.96 [−14.68, +8.47] | −4.72 [−16.60, +6.34] | 448 | −6.54 [−15.34, +1.81] | −7.85 [−17.01, +1.03] | 0.112 / 0.140 |
| V3 | T-12h | high | 446 | −3.56 [−18.11, +11.39] | −5.64 [−19.76, +9.02] | 448 | −9.15 [−18.73, +1.73] | −10.75 [−21.45, −0.47] | 0.240 / 0.296 |
| V3 | T-6h | low | 487 | −3.43 [−13.13, +6.82] | −4.96 [−13.73, +4.08] | 486 | +2.04 [−5.97, +9.78] | +0.93 [−6.16, +8.25] | 0.037 / 0.043 |
| V3 | T-6h | mid | 486 | −6.61 [−18.37, +4.03] | −8.39 [−19.70, +2.83] | 485 | −7.00 [−16.12, +1.44] | −8.31 [−16.30, +0.24] | 0.118 / 0.141 |
| V3 | T-6h | high | 486 | −5.75 [−18.54, +9.98] | −7.84 [−22.84, +6.63] | 486 | −6.91 [−16.69, +2.97] | −8.55 [−18.45, +1.44] | 0.249 / 0.304 |
| V3 | T-2h | low | 487 | −3.07 [−11.94, +6.89] | −4.60 [−14.46, +4.67] | 490 | +1.12 [−6.63, +9.09] | +0.02 [−6.91, +7.28] | 0.039 / 0.042 |
| V3 | T-2h | mid | 487 | −3.80 [−14.78, +7.00] | −5.59 [−17.54, +5.45] | 490 | −8.40 [−16.90, +0.06] | −9.70 [−17.90, −1.00] | 0.119 / 0.141 |
| V3 | T-2h | high | 487 | −6.75 [−20.13, +7.40] | −8.85 [−22.84, +6.02] | 490 | −4.85 [−14.37, +6.00] | −6.49 [−17.43, +3.17] | 0.250 / 0.303 |

**Table S8. All recalibration grids, summary.** Counts of cells whose 95% interval lies above or below zero, gross and net of a 0.03 fee, for warm-ups of 150, 300 and 500 resolved matches and two rules for when a match counts as resolved: R, the later of the last observed tick and the recorded resolution time, and R strict, scheduled start plus 24 hours. The last three columns describe the tercile gradient and the number of positive point estimates.

| Resolution rule | Warm-up | Probabilities | Cells | Gross: CI above 0 | Gross: CI below 0 | Net: CI above 0 | Net: CI below 0 | High < low tercile (gross) | Monotone low > mid > high | Positive point estimates (gross) |
|---|---|---|---|---|---|---|---|---|---|---|
| R | 300 | cal | 30 | 0 | 1 | 0 | 2 | 5/10 | 1/10 | 9 |
| R | 300 | raw | 30 | 1 | 2 | 0 | 5 | 9/10 | 3/10 | 12 |
| R | 150 | cal | 30 | 2 | 0 | 0 | 1 | 3/10 | 1/10 | 12 |
| R | 150 | raw | 30 | 0 | 0 | 0 | 2 | 9/10 | 3/10 | 14 |
| R | 500 | cal | 30 | 0 | 0 | 0 | 1 | 7/10 | 2/10 | 9 |
| R | 500 | raw | 30 | 1 | 2 | 1 | 4 | 10/10 | 7/10 | 12 |
| R strict | 300 | cal | 30 | 0 | 1 | 0 | 2 | 5/10 | 1/10 | 9 |
| R strict | 300 | raw | 30 | 1 | 2 | 1 | 5 | 10/10 | 5/10 | 13 |

**Table S9. Trading grid for the rebuild, an upper bound.** Grid of §4.5 without terciles, with V4’s offline probability assumed available at every horizon. Returns in per cent with 95% bootstrap intervals.

| Join | Horizon | Markets with a book | Trades (A / B) | Mean edge | Mean entry | Gross ROI [CI] | Net ROI [CI] | Mean profit per trade |
|---|---|---|---|---|---|---|---|---|
| loose (486) | T-24h | 183 | 123 (64 / 59) | 0.094 | 0.423 | +24.81 [+4.71, +44.56] | +23.29 [+3.15, +43.07] | +0.1050 |
| loose (486) | T-12h | 438 | 401 (192 / 209) | 0.098 | 0.413 | +3.97 [−6.49, +15.66] | +2.41 [−8.65, +13.43] | +0.0164 |

| Join | Horizon | Markets with a book | Trades (A / B) | Mean edge | Mean entry | Gross ROI [CI] | Net ROI [CI] | Mean profit per trade |
|---|---|---|---|---|---|---|---|---|
| loose (486) | T-6h | 483 | 462 (223 / 239) | 0.100 | 0.410 | +2.51 [−8.36, +12.48] | +0.94 [−9.89, +10.79] | +0.0103 |
| loose (486) | T-2h | 485 | 458 (223 / 235) | 0.101 | 0.408 | +4.27 [−5.68, +14.47] | +2.70 [−7.07, +12.38] | +0.0174 |
| strict (345) | T-24h | 129 | 81 (43 / 38) | 0.107 | 0.404 | +25.23 [−0.94, +51.00] | +23.63 [−2.93, +48.54] | +0.1020 |
| strict (345) | T-12h | 329 | 304 (144 / 160) | 0.106 | 0.401 | +8.22 [−4.06, +21.99] | +6.62 [−6.17, +18.57] | +0.0330 |
| strict (345) | T-6h | 342 | 326 (157 / 169) | 0.110 | 0.390 | +5.50 [−6.25, +18.47] | +3.86 [−9.70, +16.89] | +0.0214 |
| strict (345) | T-2h | 344 | 323 (155 / 168) | 0.111 | 0.388 | +6.24 [−6.83, +18.67] | +4.59 [−8.19, +16.65] | +0.0242 |

**Table S10. The low-edge tercile of V3 at T-12h across runs.** Gross and net returns in per cent with the canonical bootstrap interval, the interval from a second bootstrap draw on the same trades, and the split between trades that bought the long shot and trades that bought the favourite.

| Run | n | Gross [CI] | Net [CI] | Gross CI, second draw | Long-shot trades (share) | Long-shot gross [CI] | Favourite trades | Favourite gross [CI] | Tournaments |
|---|---|---|---|---|---|---|---|---|---|
| canonical (full sample) | 557 | +6.02 [−1.08, +13.12] | +4.91 [−2.03, +12.44] | [−0.75, +13.16] | 246 (44.2%) | +20.75 [+2.20, +39.15] | 311 | +1.06 [−5.91, +8.08] | 49 |
| warm-up 150, raw | 482 | +7.38 [−0.31, +14.90] | +6.28 [−1.73, +14.40] | [+0.06, +14.90] | 210 (43.6%) | +25.89 [+7.14, +46.84] | 272 | +1.24 [−6.56, +8.81] | 48 |
| warm-up 300, raw (main) | 448 | +7.68 [+0.16, +15.25] | +6.59 [−1.17, +14.59] | [−0.09, +15.53] | 192 (42.9%) | +22.30 [+1.44, +43.81] | 256 | +2.98 [−4.72, +10.22] | 44 |
| warm-up 500, raw | 377 | +10.10 [+1.42, +18.66] | +9.00 [+0.69, +17.27] | [+1.54, +18.93] | 163 (43.2%) | +24.24 [+2.05, +46.59] | 214 | +5.42 [−3.00, +13.26] | 39 |
| strict rule, warm-up 300, raw | 425 | +10.01 [+2.17, +17.60] | +8.93 [+0.98, +16.62] | [+1.68, +17.73] | 185 (43.5%) | +24.08 [+2.71, +45.96] | 240 | +5.35 [−2.06, +13.06] | 43 |
| warm-up 300, recalibrated | 447 | −6.25 [−15.50, +2.47] | −7.74 [−17.06, +1.77] | [−15.72, +3.42] | 270 (60.4%) | −4.23 [−19.46, +10.16] | 177 | −8.20 [−20.61, +4.21] | 46 |

**Table S11. The model against naive strategies on the same markets.** Paired differences in return, in percentage points, between the model’s trades in the cell and buying the long shot or the favourite on the same markets, with 95% intervals from bootstraps over markets and over tournaments.

| Run | Returns | Difference | Markets | Tournaments | Points | CI markets | CI tournaments |
|---|---|---|---|---|---|---|---|
| canonical (full sample) | gross | model − long shot | 556 | 49 | +1.63 | [−12.58, +16.40] | [−9.81, +14.18] |
| canonical (full sample) | gross | model − favourite | 556 | 49 | +10.80 | [+2.54, +19.77] | [+1.13, +19.62] |
| canonical (full sample) | net | model − long shot | 556 | 49 | +2.45 | [−11.74, +17.24] | [−9.01, +14.88] |
| canonical (full sample) | net | model − favourite | 556 | 49 | +10.50 | [+2.25, +19.46] | [+0.81, +19.26] |
| warm-up 150, raw | gross | model − long shot | 481 | 48 | +1.13 | [−14.41, +16.19] | [−12.17, +14.67] |
| warm-up 150, raw | gross | model − favourite | 481 | 48 | +13.05 | [+4.40, +22.37] | [+2.29, +22.77] |
| warm-up 150, raw | net | model − long shot | 481 | 48 | +1.96 | [−13.61, +17.01] | [−11.34, +15.49] |
| warm-up 150, raw | net | model − favourite | 481 | 48 | +12.76 | [+4.12, +22.01] | [+1.96, +22.46] |
| warm-up 300, raw (main) | gross | model − long shot | 447 | 44 | +5.55 | [−10.46, +21.39] | [−8.04, +17.97] |
| warm-up 300, raw (main) | gross | model − favourite | 447 | 44 | +11.66 | [+2.31, +21.41] | [+0.48, +21.49] |
| warm-up 300, raw (main) | net | model − long shot | 447 | 44 | +6.38 | [−9.60, +22.22] | [−7.14, +18.83] |
| warm-up 300, raw (main) | net | model − favourite | 447 | 44 | +11.37 | [+2.06, +21.13] | [+0.18, +21.22] |
| warm-up 500, raw | gross | model − long shot | 376 | 39 | +10.09 | [−8.24, +26.92] | [−3.18, +24.43] |
| warm-up 500, raw | gross | model − favourite | 376 | 39 | +13.21 | [+2.70, +23.08] | [+0.49, +25.21] |
| warm-up 500, raw | net | model − long shot | 376 | 39 | +10.92 | [−7.43, +27.69] | [−2.36, +25.16] |

| Run | Returns | Difference | Markets | Tournaments | Points | CI markets | CI tournaments |
|---|---|---|---|---|---|---|---|
| warm-up 500, raw | net | model − favourite | 376 | 39 | +12.92 | [+2.41, +22.73] | [+0.25, +24.91] |
| strict rule, warm-up 300, raw | gross | model − long shot | 424 | 43 | +10.00 | [−6.24, +26.73] | [−2.90, +21.60] |
| strict rule, warm-up 300, raw | gross | model − favourite | 424 | 43 | +13.18 | [+2.84, +22.54] | [+1.72, +23.96] |
| strict rule, warm-up 300, raw | net | model − long shot | 424 | 43 | +10.84 | [−5.39, +27.55] | [−2.05, +22.38] |
| strict rule, warm-up 300, raw | net | model − favourite | 424 | 43 | +12.89 | [+2.58, +22.25] | [+1.44, +23.67] |
| warm-up 300, recalibrated | gross | model − long shot | 445 | 46 | −7.25 | [−20.54, +6.29] | [−20.11, +4.89] |
| warm-up 300, recalibrated | gross | model − favourite | 445 | 46 | −3.19 | [−15.67, +11.45] | [−13.93, +8.81] |
| warm-up 300, recalibrated | net | model − long shot | 445 | 46 | −6.98 | [−20.26, +6.55] | [−19.82, +5.21] |
| warm-up 300, recalibrated | net | model − favourite | 445 | 46 | −3.57 | [−16.02, +11.04] | [−14.31, +8.47] |

**Table S12. Discrimination by book quality at the moment the model writes.** Entries are AUCs. The market is re-read at each market’s own first-scan timestamp; bins are the spread of that quote. Paired differences carry 95% bootstrap intervals. Both sides are quoted for every market; no bid or ask is missing at the read. In the widest bin the quote is a placeholder of roughly 0.03 against 0.97 and its mid is uninformative.

| Model | Spread at read | $n$ | Market at read | Model | Market at T0 | Model − market at read | Market at T0 − market at read |
|---|---|---|---|---|---|---|---|
| V2 | [0, 0.02] | 320 | 0.719 | 0.685 | 0.710 | −0.034 [−0.083, +0.015] | −0.009 [−0.023, +0.004] |
| V2 | (0.02, 0.05] | 130 | 0.726 | 0.629 | 0.741 | −0.098 [−0.175, −0.020] | +0.014 [−0.003, +0.032] |
| V2 | (0.05, 0.10] | 174 | 0.741 | 0.630 | 0.771 | −0.110 [−0.183, −0.038] | +0.030 [−0.001, +0.061] |
| V2 | (0.10, 1.0] | 1,297 | 0.506 | 0.627 | 0.742 | +0.121 [+0.079, +0.163] | +0.236 [+0.195, +0.276] |
| V3 | [0, 0.02] | 322 | 0.723 | 0.625 | 0.713 | −0.097 [−0.147, −0.047] | −0.009 [−0.023, +0.004] |
| V3 | (0.02, 0.05] | 130 | 0.726 | 0.654 | 0.741 | −0.073 [−0.156, +0.010] | +0.014 [−0.003, +0.032] |
| V3 | (0.05, 0.10] | 174 | 0.741 | 0.657 | 0.771 | −0.084 [−0.167, −0.001] | +0.030 [−0.001, +0.061] |
| V3 | (0.10, 1.0] | 1,299 | 0.504 | 0.619 | 0.743 | +0.115 [+0.073, +0.157] | +0.239 [+0.199, +0.279] |

**Table S13. Market calibration by horizon.** The floor is the calibration error a perfectly calibrated forecaster incurs at that sample size; the ratio is ECE10 divided by it. $Z$ is the Spiegelhalter statistic, positive for prices that are too spread. At T-24h the statistic is carried by one price bin: the 66 markets quoted between 0.10 and 0.20 supply 38.3% of its numerator on 4.1% of the sample, and removing them leaves $Z = +1.98$ ($p = 0.047$); S5 reads the row accordingly.

| Horizon | $n$ | ECE10 | Floor | Ratio | $Z$ | $p$ |
|---|---|---|---|---|---|---|
| T-30h | 1,425 | 0.0231 | 0.0265 | 0.87 | +2.41 | 0.016 |
| T-24h | 1,611 | 0.0285 | 0.0253 | 1.13 | +3.00 | 0.0027 |
| T-12h | 3,562 | 0.0229 | 0.0172 | 1.33 | +1.17 | 0.243 |
| T-6h | 4,942 | 0.0106 | 0.0148 | 0.71 | +0.17 | 0.864 |
| T-2h | 5,344 | 0.0060 | 0.0142 | 0.42 | −0.10 | 0.919 |
| T-30m | 5,442 | 0.0090 | 0.0142 | 0.63 | −0.02 | 0.987 |
| T0 | 5,498 | 0.0088 | 0.0139 | 0.63 | −0.27 | 0.791 |

**Table S14. Trading grid.** Thirty cells, entry at the ask of the purchased side, held to resolution. Gross ROI carries no fee. Terciles are cut on the executable edge within each version-by-horizon cell. No cell has a gross lower bound above zero.

| Model | Horizon | Tercile | $n$ | Entry | Gross ROI, % [95% CI] | Profit per unit notional [95% CI] |
| --- | --- | --- | --- | --- | --- | --- |
| V2 | T-30h | low | 215 | 0.594 | −3.71 [−13.9, 6.4] | −0.0221 [−0.082, 0.038] |
| V2 | T-30h | mid | 215 | 0.539 | +0.10 [−11.5, 11.9] | +0.0005 [−0.068, 0.065] |
| V2 | T-30h | high | 215 | 0.457 | −0.27 [−14.4, 14.2] | −0.0013 [−0.071, 0.061] |
| V2 | T-24h | low | 253 | 0.570 | −0.08 [−9.3, 9.0] | −0.0005 [−0.056, 0.050] |
| V2 | T-24h | mid | 252 | 0.536 | −6.80 [−17.8, 4.0] | −0.0365 [−0.095, 0.023] |
| V2 | T-24h | high | 252 | 0.454 | −2.96 [−15.6, 10.3] | −0.0135 [−0.070, 0.047] |
| V2 | T-12h | low | 557 | 0.541 | +1.63 [−4.9, 8.0] | +0.0088 [−0.027, 0.045] |
| V2 | T-12h | mid | 557 | 0.523 | −6.65 [−14.5, 0.9] | −0.0348 [−0.074, 0.003] |
| V2 | T-12h | high | 557 | 0.423 | −7.96 [−17.2, 0.8] | −0.0337 [−0.069, 0.006] |
| V2 | T-6h | low | 607 | 0.530 | +1.55 [−4.5, 8.0] | +0.0082 [−0.026, 0.046] |
| V2 | T-6h | mid | 606 | 0.523 | −6.06 [−13.1, 1.1] | −0.0317 [−0.066, 0.005] |
| V2 | T-6h | high | 606 | 0.409 | −5.54 [−15.1, 3.5] | −0.0226 [−0.058, 0.013] |
| V2 | T-2h | low | 609 | 0.531 | −0.53 [−6.5, 6.2] | −0.0028 [−0.037, 0.030] |
| V2 | T-2h | mid | 608 | 0.521 | −1.76 [−9.2, 5.3] | −0.0092 [−0.045, 0.028] |
| V2 | T-2h | high | 608 | 0.405 | −7.34 [−16.5, 2.3] | −0.0297 [−0.069, 0.006] |
| V3 | T-30h | low | 211 | 0.517 | +0.88 [−11.2, 11.6] | +0.0045 [−0.060, 0.063] |
| V3 | T-30h | mid | 211 | 0.508 | +3.50 [−7.6, 15.7] | +0.0178 [−0.041, 0.078] |
| V3 | T-30h | high | 211 | 0.414 | −1.51 [−17.8, 14.2] | −0.0063 [−0.073, 0.060] |
| V3 | T-24h | low | 246 | 0.532 | +1.63 [−9.8, 12.7] | +0.0087 [−0.050, 0.068] |
| V3 | T-24h | mid | 246 | 0.511 | +1.04 [−10.3, 12.0] | +0.0053 [−0.053, 0.064] |
| V3 | T-24h | high | 246 | 0.408 | −3.48 [−18.1, 10.8] | −0.0142 [−0.072, 0.043] |
| V3 | T-12h | low | 557 | 0.525 | +6.02 [−1.1, 13.1] | +0.0316 [−0.007, 0.070] |
| V3 | T-12h | mid | 556 | 0.493 | −6.28 [−14.2, 1.6] | −0.0310 [−0.069, 0.005] |
| V3 | T-12h | high | 556 | 0.400 | −10.01 [−19.7, −0.5] | −0.0400 [−0.078, −0.003] |
| V3 | T-6h | low | 604 | 0.514 | +0.81 [−5.7, 7.7] | +0.0041 [−0.034, 0.038] |
| V3 | T-6h | mid | 603 | 0.487 | −6.08 [−13.3, 1.9] | −0.0296 [−0.065, 0.007] |
| V3 | T-6h | high | 603 | 0.386 | −6.35 [−16.2, 3.5] | −0.0245 [−0.059, 0.010] |
| V3 | T-2h | low | 611 | 0.516 | +0.21 [−6.6, 7.2] | +0.0011 [−0.035, 0.035] |
| V3 | T-2h | mid | 610 | 0.488 | −5.54 [−12.7, 1.7] | −0.0270 [−0.065, 0.009] |
| V3 | T-2h | high | 610 | 0.381 | −5.42 [−14.2, 4.1] | −0.0207 [−0.058, 0.015] |

**Figure S1. The rebuilt model against the market on their 486 common matches.** Reliability curves for V4 and for the market mid at the anchor, with each series’ ECE10, its ratio to its own null floor, and its Spiegelhalter statistic.

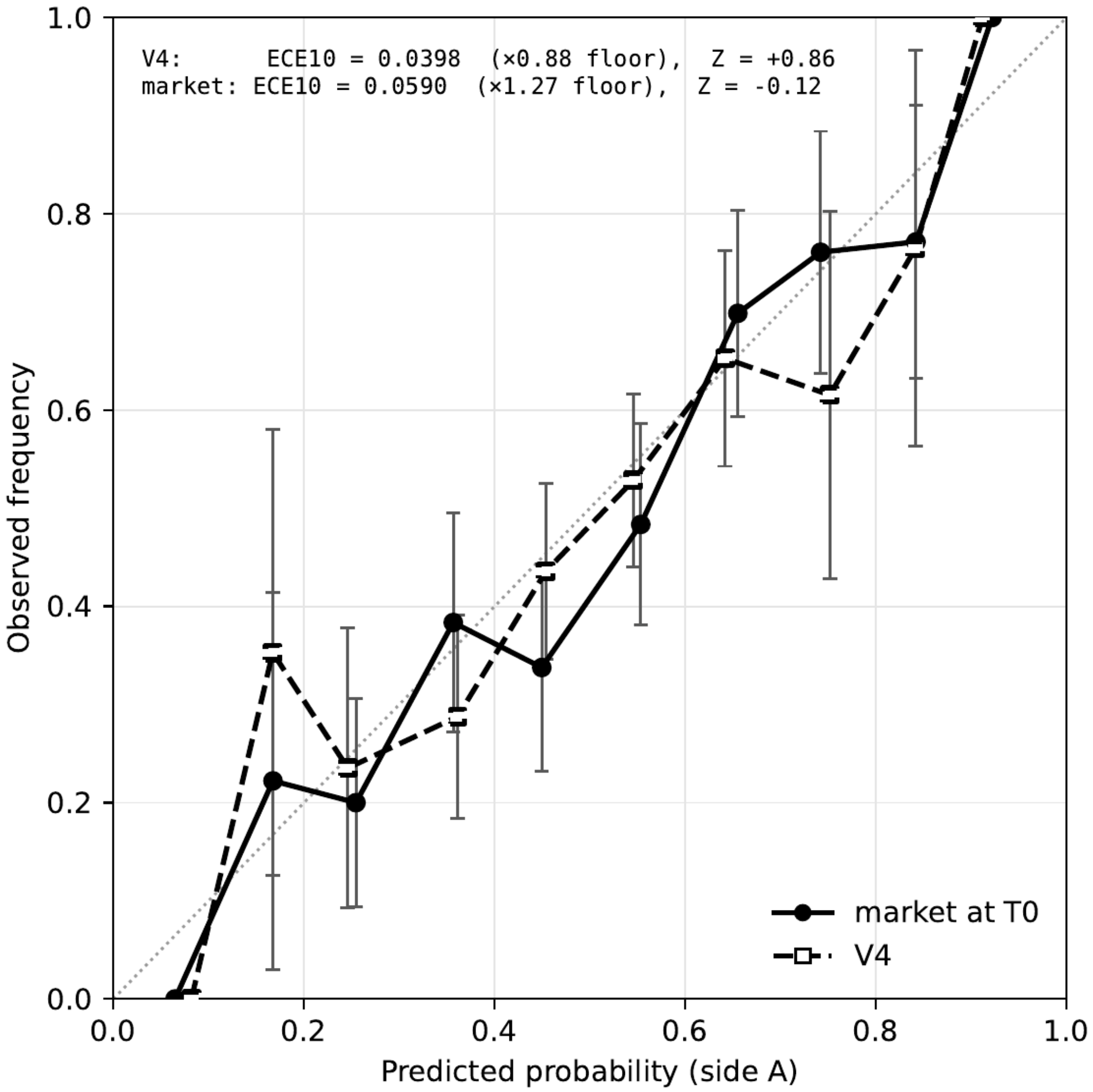

**Figure S2. Incremental fit by horizon, pooled over book quality.** Partial $r^2$ of the model probability in the pre-start price regression, controlling for the current mid, both ensembles, T-24h to T-30m, computed as $t^{2/(t}2$ + df) and agreeing with Table 4 of the main text at every point.

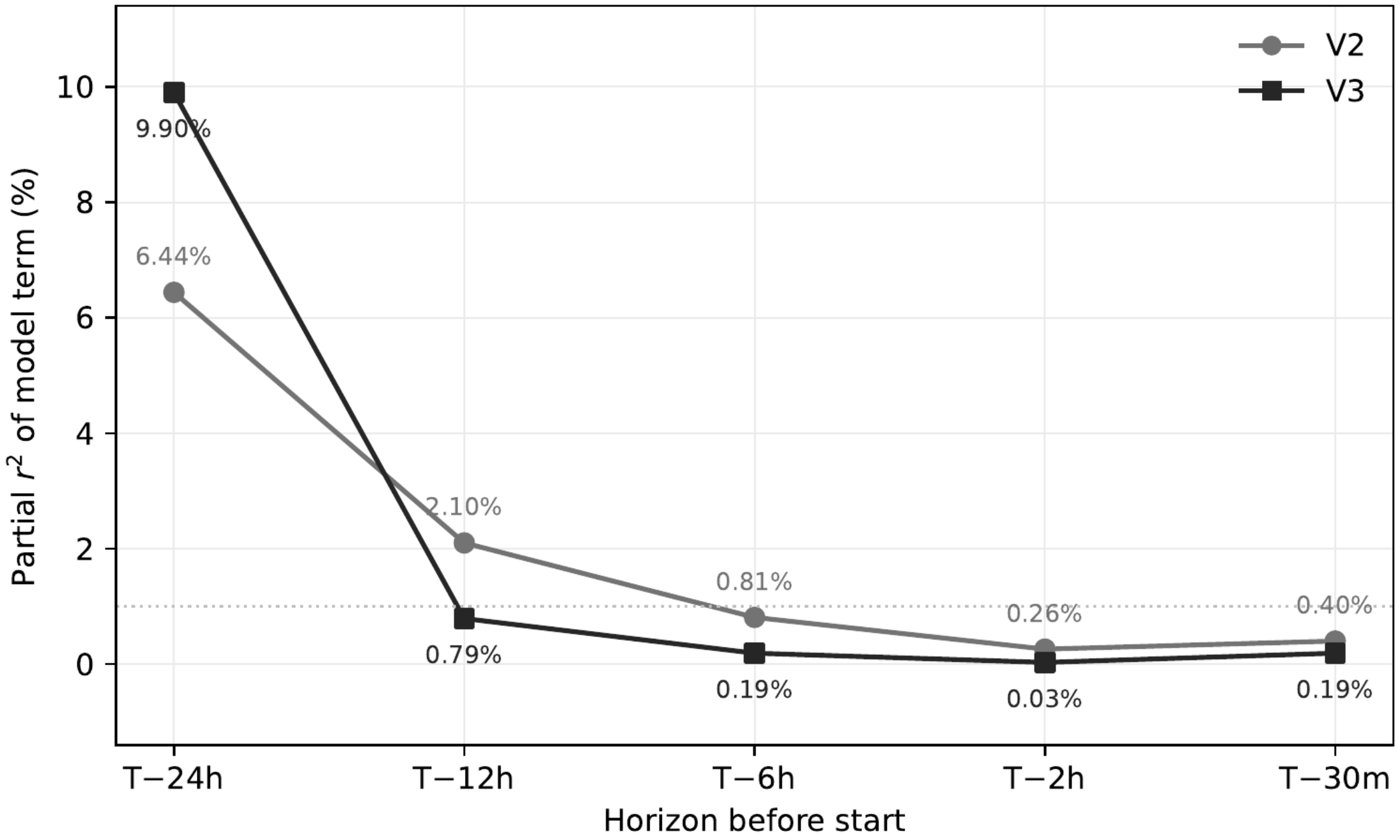

V2
V3
Partial $r^2$ of model term (%)
10
8
6
4
2
0
9.90%
6.44%
2.10%
0.79%
0.81%
0.19%
0.26%
0.03%
0.40%
0.19%
T−24h
T−12h
T−6h
T−2h
T−30m
Horizon before start